\documentclass[reprint,superscriptaddress,amsmath,amssymb,aps,prd,floatfix]{revtex4-2}

\usepackage{array}
\usepackage{graphicx}% Include figure files
\usepackage{dcolumn}% Align table columns on decimal point
\usepackage{bm}% bold math
\usepackage{hyperref}% add hypertext capabilities
\usepackage{amsfonts,stackengine}
\setstackgap{S}{-1.5pt}

\usepackage[dvipsnames]{xcolor}
\usepackage[mathlines]{lineno}% Enable numbering of text and display math
\usepackage{tabularx}
\usepackage{subfigure}
\usepackage{multirow}
\usepackage{gensymb}
\usepackage[normalem]{ulem}
\usepackage[export]{adjustbox}
\usepackage{url}

\usepackage{academicons}
\usepackage{float}

\hypersetup{
    pdfnewwindow=true,    % links in new window
    colorlinks=true,      % false: boxed links; true: colored links
    linkcolor=blue,       % color of internal links
    citecolor=blue,       % color of links to bibliography
    filecolor=blue,       % color of file links
    urlcolor=blue         % color of external links
}

\newcommand{\orcid}[1]{\href{https://orcid.org/#1}{\textcolor[HTML]{A6CE39}{\aiOrcid}}}

\newcolumntype{Y}{>{\centering\arraybackslash}X}

\usepackage{natbib}
\begin{document}
\title{Monte Carlo Simulation of Earth Atmospheric Gamma Rays}

\author{Ben~Y.~O.~Xu\,\orcid{0009-0001-6090-1084}}
\email{benxu@link.cuhk.edu.hk}
\affiliation{
Department of Physics, The Chinese University of Hong Kong, Shatin, Hong Kong, China}

\author{Chingam~Fong\,\orcid{0009-0002-3492-9849}}
\affiliation{
Department of Physics, The Chinese University of Hong Kong, Shatin, Hong Kong, China}
\affiliation{
Institute of High Energy Physics, Chinese Academy of Sciences}

\author{Kenny~C.~Y.~Ng\,\orcid{0000-0001-8016-2170}}
\email{kcyng@phy.cuhk.edu.hk}
\affiliation{
Department of Physics, The Chinese University of Hong Kong, Shatin, Hong Kong, China}

\author{Zhe~Li\,\orcid{0000-0002-7065-8452}}
\affiliation{
Institute of High Energy Physics, Chinese Academy of Sciences}

\date{\textcolor{blue}{December 1, 2026}}

% ===== Abstract ===== #

\begin{abstract}
\par We present a \textsc{Geant4}-based Monte Carlo simulation framework designed to model atmospheric $\gamma$-ray production within the range of $0.1-100~\text{GeV}$. The framework integrates state-of-the-art atmospheric (\textsc{NRLMSIS2.0}) and magnetospheric (\textsc{IGRF-14} + \textsc{TA16}) models. We benchmark our simulation results against \textsc{Fermi-LAT} observations, and show that the energy spectrum and angular distribution of Earth atmospheric $\gamma$-rays from our simulation broadly agree with the observations, showing only an underestimation of intensity of $\sim50\%$ at small nadir angle $30^\circ<\theta_\gamma<60^\circ$. Furthermore, we evaluate the atmospheric $\gamma$-ray variation during geomagnetic storm, and showed that the change of geomagnetic field during a moderate storm does not produce a major impact on the $\gamma$-ray intensity.
\end{abstract}

% \pacs{Valid PACS appear here}

\maketitle

% ====== INTRODUCTION ====== %
\section{\label{sec:intro}Introduction}
% Explain what are Earth-limb gamma-rays
\par Earth's atmospheric gamma-ray ($\gamma$-ray) emission is produced primarily by cosmic-ray cascades started by interactions between cosmic rays (CRs) and the atmosphere. First observed with balloon-borne instrument as early as 1949~\cite{Carlson_1950}, the atmospheric $\gamma$-ray emission has since been measured in greater details by various balloon flight experiments~\cite{Fichtel_1969, Kinzer_1974, Fishman_1976, Ryan_1977, Schoenfelder_1977} and satellite missions, such as the third Orbiting Solar Observatory (OSO-3)~\cite{Kraushaar_1972}, the second Small Astronomy Satellite (SAS-2)~\cite{Thompson_1981}, the Energetic $\gamma$-ray Experiment Telescope (EGRET)~\cite{Petry_2005}, and the Fermi Large Area Telescope (\textsc{Fermi-LAT})~\cite{Abdo_2009}.

\par Two main features have been reported in these observations. Firstly, $\gamma$-ray intensity peaks sharply toward the Earth's horizon. These Earth-limb $\gamma$-rays are mainly produced by CRs that enter the atmosphere at grazing incidence, providing a sufficient large line-of-sight column density while allowing produced $\gamma$-rays to escape without significant attenuation. This is known as the limb-brightening effect. Secondly, a higher flux of $\gamma$-rays arrives from the west than from the east at a given location~\cite{Rossi_1930}. Since CRs consist predominantly positively charged, they are deflected more readily by the geomagnetic field when they are coming from the west than from the east. This is the East-West effect.

\par Modeling atmospheric $\gamma$-ray emission from the Earth is important for a few reasons. First, for space-based $\gamma$-ray astronomical observations like \textsc{Fermi-LAT}, the Earth-limb constitutes an intense background. Understanding this background is important for data filtering and calibration. Second, atmospheric $\gamma$-rays serve as a probe of particle interaction physics, geomagnetic field, and solar modulation. The study of atmospheric $\gamma$-rays helps us better understand these elements. For example, the Earth-limb $\gamma$-ray spectrum has been used to infer the CR proton spectrum~\cite{Ackermann_2014}, and study the geomagnetic cutoffs for CRs~\cite{Madlee_2020}. Last but not least, comparing the observed fluxes with numerical prediction provides a test of current understanding of underlying physics, for instance particle interaction models, CR spectrum, and geomagnetic field models.

% Previous work
\par Prior to this work, the shower production and photon attenuation were first theoretically calculated to predict the limb-brightening effect in~\cite{Stecker_1973}. Later, a more realistic three-dimensional Monte Carlo (MC) calculation on the production of atmospheric $\gamma$-rays was performed in~\cite{Morris_1984}, producing reasonable agreement with the energy and directional dependence of $\gamma$-rays by various balloon-borne and spacecraft instruments. There are also various general-purpose MC tools that simulate CR
transport through planetary atmospheres~\cite{Desorgher_2006, Banjac_2019}.

\par However, the last simulation study on Earth atmospheric $\gamma$-ray was done more than 30 years ago. With modern physics models, there is a need to review our understanding of this subject. In this work, we present a \textsc{Geant4}-based~\cite{Allison_2016} simulation framework designed to model atmospheric $\gamma$-ray production, which integrates the state-of-the-art atmosphere model (\textsc{NRLMSIS2.0}~\cite{Emmert_2020}) and geomagnetic field models (\textsc{IGRF-14}~\cite{Beggan_2026}+\textsc{TA16}~\cite{Andreeva_2016_b, Andreeva_2016}).

% Index
\par The rest of the paper is organized as follows: We introduce our simulation framework in Section~\ref{sec_1} and Section~\ref{sec_2}; we benchmark the simulated energy spectra and angular distributions against \textsc{Fermi-LAT} observations in Section~\ref{sec_3}; we evaluate the impact of storm-time geomagnetic shielding weakening on Earth-limb fluxes in Section~\ref{sec_4}; finally, we discuss the directions for future work in Section~\ref{sec:future work}.

\section{\label{sec_1} Simulation}
\par We have developed a simulation framework using the \textsc{Geant4} toolkit~\cite{Allison_2016} as the core physics engine to model 3D particle transport through matter. The simulation code is publicly available on \textsc{Github} \href{https://github.com/xuyuon/Hipo}{https://github.com/xuyuon/Hipo}. We deployed state-of-the-art models for the atmosphere, geomagnetic field, particle interactions, and primary CR flux, all of which are detailed in the subsequent sections.

\subsection{\label{sec:Simulation Procedures}Simulation Procedures}
% Set up
\par In this simulation, the Earth is modeled as a perfect sphere with a radius of $R_E=6371.2~\text{km}$, and the atmosphere is modeled as a spherical shell with variable density on top of the Earth up to altitude of $100~\text{km}$ (further details in Section~\ref{sec:Atmospheric Model}). We further define three concentric spheres centered on the Earth:
\begin{enumerate}
    \item Escape sphere (with radius $R_{\text{esc}}=10R_E$): We assume that the geomagnetic field outside the sphere has negligible influence on the galactic cosmic ray (GCR), so that the GCRs enters the Earth isotropically through this surface.
    \item Initialization sphere (with radius $R_{\text{ini}}=R_E+100~\text{km}$): The surface where primary CR particles are initialized. The surface coincides with the top of atmosphere that this work models up to. We assume that CR primaries only undergo particle interactions below this altitude.
    \item Detection sphere (with radius $R_{\text{det}}=R_E+565~\text{km}$): The target boundary for recording $\gamma$ hit. We keep this in the same altitude as \textsc{Fermi-LAT} to compare with its data.
\end{enumerate}

\begin{figure}[t]
    \centering
    \includegraphics[width=\linewidth]{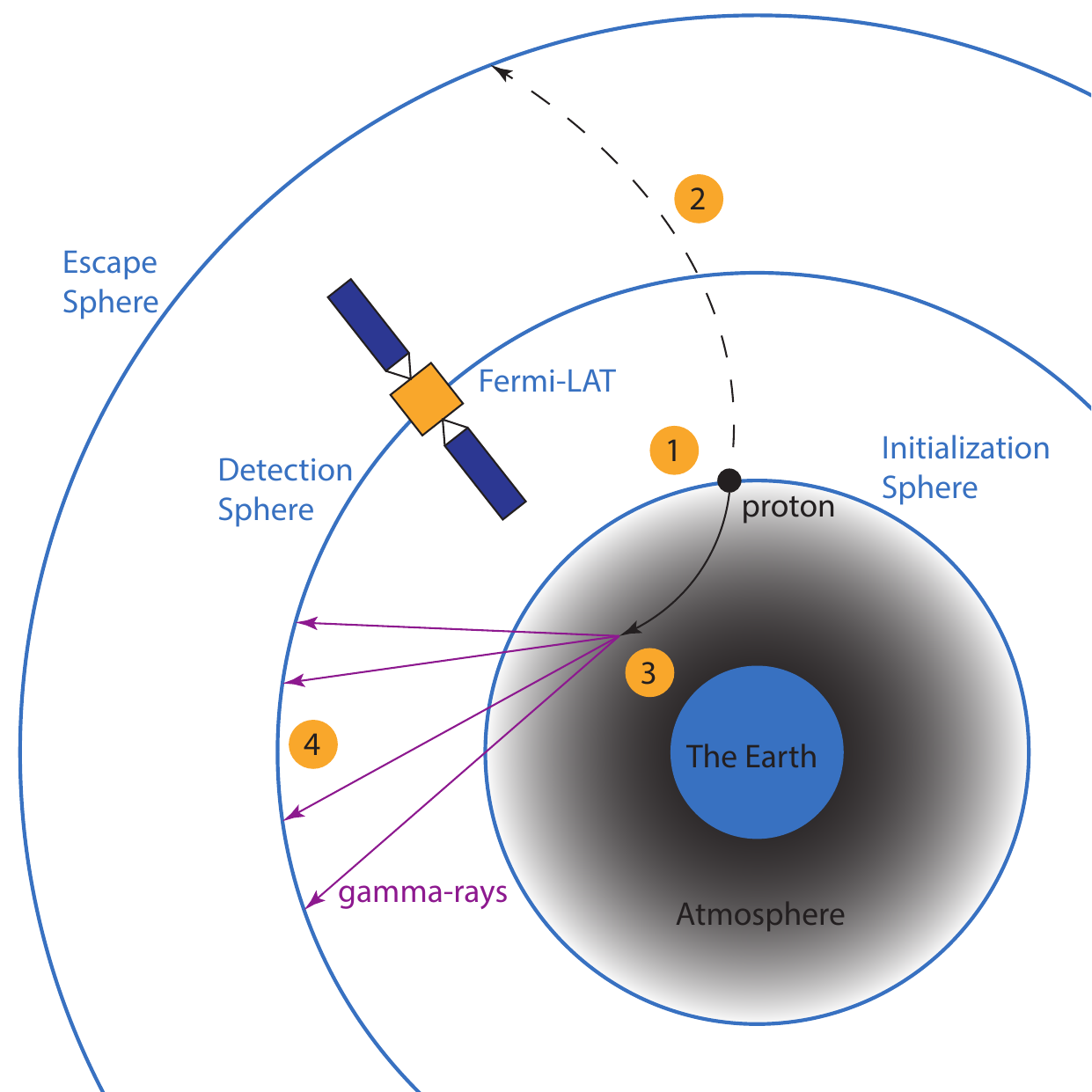}
    \caption{The simulation workflow: (1) CR primaries are sampled on the initialization sphere; (2) Candidate particles are back-traced to the escape sphere; (3) Accepted candidate particles are initialized on the initialization sphere, and undergo interactions with the atmosphere; (4) $\gamma$-rays are produced and registered on the detection sphere. The diagram is not drawn to scale.}
    \label{fig:simulation flow}
\end{figure}

% Initialization
\par Fig.~\ref{fig:simulation flow} illustrates the overall simulation workflow. We first generate a batch of CR primaries of species $i$ on the initialization sphere according to an injection distribution $p_{\text{inj}}(\vec{x_i})$, where $\vec{x_i}$ is the initial parameter of injected particles of species $i$. In this work, we consider only protons and $\alpha$-particles, so $i=\text{proton},\alpha$. The initial parameter $\vec{x_i}$ contains the longitude $\lambda_i$ and colatitude $\delta_i$ on the initialization sphere, nadir angle $\theta_i$ and azimuthal angle $\phi_i$ of the momentum direction about the nadir direction, and the kinetic energy per nucleon $E_i$ of the particle:
\begin{equation}
    \vec{x_i}=\{ \delta_i, \lambda_i, \theta_i, \phi_i, E_i\}.
    \label{eq:initial parameters}
\end{equation}

\par
\begin{figure*}[t]
    \centering
    \includegraphics[width=\linewidth]{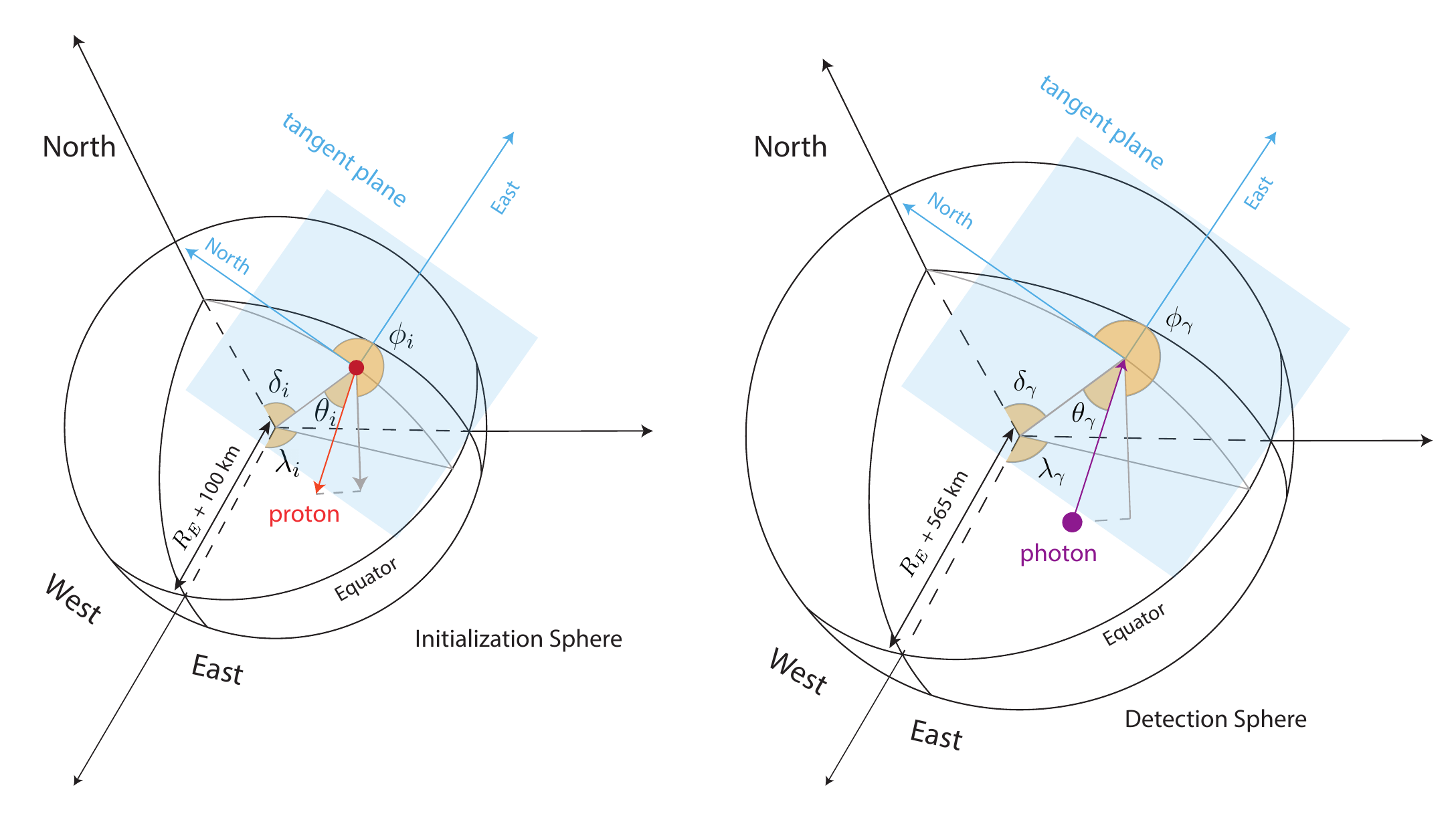}
    \caption{The left panel shows the coordinate system we use to describe the position and momentum of injected CR primaries: longitude $\lambda_i$ and colatitude $\delta_i$ on the initialization sphere, nadir angle $\theta_i$ and azimuthal angle $\phi_i$ of the momentum direction about the nadir direction. The right panel shows the coordinate system we use to describe the position and momentum of $\gamma$-rays recorded on the detection sphere: longitude $\lambda_\gamma$ and colatitude $\delta_\gamma$ on the detection sphere, nadir angle $\theta_\gamma$ and azimuthal angle $\phi_\gamma$ to the arrival direction (the direction antiparallel to the momentum direction of the photon). $\phi_i$ and $\phi_\gamma$ are defined such that $0^\circ$ points to the North, and $90^\circ$ points to the East.
    }
    \label{fig:angle_def}
\end{figure*}

 Fig.~\ref{fig:angle_def} illustrates the definitions of the angles.

% Backtracing
\par To account for the geomagnetic shielding effect, we use the back-tracing method described in~\cite{Zuccon_2003}. For each primary particle, we back-trace the trajectory of its corresponding antiparticle with the same energy and reversed momentum direction until one of the following conditions is satisfied: (1) the particle reaches the escape sphere, (2) the particle re-enters the initialization sphere, or (3) a maximum travel distance limit (in this work we define it to be $5\times2\pi R_{\text{esc}}$) is reached before satisfying condition (1) or (2). Trajectories satisfying condition (1) are allowed trajectories, whereas those satisfying condition (2) are forbidden. Only particles corresponding to allowed trajectories are collected for the final simulation. Only a negligible fraction of events ($<0.1\%$) reach condition (3).

% Cascade
\par The accepted particles are then initialized on the initialization sphere for particle interaction simulation. The simulation volume is set to be between the altitude of $0~\text{km}$ and $600~\text{km}$, which is slightly above the detection sphere. Any particle that leaves the simulation volume is discarded, and any particle hitting the inner boundary is assumed to be completely absorbed by the Earth's crust. Secondary $\gamma$-rays that cross the detection sphere are collected as output.

\subsection{\label{sec:instrument} Primary Cosmic Ray Flux}
% LIS spectrum
\par The primary CR flux adopted in this study is the solar modulated local interstellar spectra (LIS). We adopt the LIS parameterizations provided by~\cite{Vos_2015, Väisänen_2023} to model the unmodulated flux of the $i$-th GCR species outside the heliosphere. The differential intensity $J_{\text{LIS},i}(E)$ in units of $\text{nuc}(\text{m}^2~\text{s}~\text{sr}~\text{GeV/nuc})^{-1}$, is given by:
\begin{equation}
    J_{\text{LIS},i}(E) = C_i \cdot 2.7\times10^3 \cdot \frac{E^{1.12}}{\beta^2} \left(\frac{E+0.67}{1.67}\right)^{-3.93},
    \label{eq:LIS}
\end{equation}
where $E$ denotes the kinetic energy per nucleon in $\text{GeV}$, and $\beta=v/c$ is the relative velocity of the particle to the speed of light. The scaling factor $C_i$ represents the ratio of the $i$-th GCR species relative to protons~\cite{Koldobskiy_2019,Väisänen_2023}. By definition, $C_p=1$ for protons, whereas for $\alpha$-particles, we use the number given in~\cite{Väisänen_2023}:
\begin{equation}
    C_\alpha = 4.3\times10^{-9}\phi^2 - 6.2\times10^{-7}\phi + 0.337,
    \label{eq:alpha_proton_ratio}
\end{equation}
where $\phi$ is the solar modulation parameter in $\text{MV}$. Using this value for $C_\alpha$ effectively accounts for the contributions of heavier nuclei ($Z > 2$) as well~\cite{Väisänen_2023}.

% Solar Modulation
\par The GCR flux is modified by solar activity near Earth (at a distance of $1~\text{AU}$ from the Sun), which can be modeled via the force-field approximation~\cite{Moraal_2013}:
\begin{equation}
    J_i(E,\phi) = J_{\text{LIS},i}(E+\Phi) \frac{E(E+2E_r)}{(E+\Phi)(E+\Phi+2E_r)},
    \label{eq:solar_modulation}
\end{equation}
where $E_r$ is the rest energy per nucleon ($0.938~\text{GeV}$ for protons and $0.932~\text{GeV}$ for $\alpha$-particles), and $\Phi$ is the solar modulation function in $\text{GV}$ defined by:
\begin{equation}
    \Phi = \frac{Z_e}{A}\frac{\phi}{10^3},
    \label{eq:modulation_function}
\end{equation}
where $Z_e$ and $A$ denote the charge and mass number of the particle respectively. In this work, we use the monthly mean value of solar modulation potential $\phi$ provided in~\cite{Usoskin_2017}. The explicit values used in each simulation are listed in Appendix~\ref{sec:Simulation Input Parameters}.

\subsection{\label{sec:Magnetic Field Model} Magnetic Field}
% Magnetic field model
\par The geomagnetic field has two components, namely the internal magnetic field produced by internal sources primarily inside Earth’s core~\cite{IGRF-13}, and the external field generated mainly by extraterrestrial sources, such as currents in the magnetospheric plasma~\cite{Andreeva_2016_b}. The internal geomagnetic field is modeled as spherical harmonics using the \textsc{IGRF-14} model~\cite{Beggan_2026}, while the external field is modeled using the \textsc{TA16}~\cite{Andreeva_2016_b, Andreeva_2016}, in which the field is represented as a weighted sum of radial basis functions (RBF). We model the geomagnetic field in the region enclosed by the escape sphere. The input parameters for the simulations are detailed in Appendix~\ref{sec:Simulation Input Parameters}. 

\par The geomagnetic field is included in both back-tracing and particle interaction simulation. The trajectories of charged particles in the magnetic fields are calculated by solving the equation of motion for relativistic Lorentz force, using 5th order Dormand Prince method~\cite{Dormand_1980} with adaptive step-size control. The minimal integration step size is chosen to be $100~\text{m}$, and the relative integration error of the position and momentum per step is constrained to $10^{-5}<\epsilon<10^{-3}$. The \textsc{IGRF-14} field has an approximate spatial resolution of $2965~\text{km}$~\cite{Beggan_2026}, and \textsc{TA16} is resolved on the scale of the RBF node spacing, of order $\sim R_E=6371.2~\text{km}$~\cite{Andreeva_2016}. Therefore, neither model should contain field structures on the scales that the integration would fail to resolve. To improve computational efficiency, we switch off the computationally heavy external field model \textsc{TA16} during the particle interaction simulation within the initialization sphere. Since the magnitude of the \textsc{TA16} field within this region is typically $\sim0.1\%$ of the dominant \textsc{IGRF-14} field, it is expected to introduce a negligible effect on particle propagation.

\subsection{\label{sec:Atmospheric Model}Atmospheric Model}
% Geometry of the atmosphere
% Density and composition of atmosphere
\par The atmosphere is modeled as 200 concentric spherical shells extending from sea level to an altitude of $100~\text{km}$, with each shell having a uniform thickness of $0.5~\text{km}$. Each shell is further divided into an $18\times18$ grid of patches with equal intervals of latitude ($10^\circ$) and longitude ($20^\circ$). We assume that particle interactions leading to $\gamma$-rays occur only within these gridded patches. Each cell is assigned uniform densities of H, He, O, N and Ar, evaluated with \textsc{NRLMSIS2.0}~\cite{Emmert_2020} at the cell midpoint. \textsc{NRLMSIS2.0} atmospheric model is an empirical, global model of the Earth's atmosphere, and it takes the input of date time, solar activity, and geomagnetic activity~\cite{Emmert_2020}. The detailed values of these input parameters are presented in Appendix~\ref{sec:Simulation Input Parameters}.

\subsection{\label{sec:Interaction Physics}Interaction Physics}
% Simulation Energy and Physics List
\par The primary CR kinetic energy range considered in this simulation spans from $1~\text{GeV}$ to $1000~\text{GeV}$. We employ the \textsc{FTFP\_BERT} physics list, which is recommended for CR applications, provided in the \textsc{Geant4} simulation toolkit~\cite{Allison_2016, Geant4_FTFP_BERT}. In this physics list, the Bertini cascade model is used for interactions between $0$ to $6~\text{GeV}$~\cite{Heikkinen_2003}, while the Fritiof string model is used over the range $3~\text{GeV}$ to $100~\text{TeV}$. In the $3\text{--}6~\text{GeV}$ energy overlap interval, Bertini is invoked with a probability that decreases linearly from 1.0 to 0.0, and FTF is invoked with the complementary probability~\cite{Geant4_FTFP_BERT}. 

\par To improve computational efficiency during particle propagation, secondary particles are killed if their kinetic energy drops below $100~\text{MeV}$ or $0.1\%$ of the initial energy of their corresponding primary particle. The dominant physical processes modeled in this framework include hadronic interactions and decays, electron/positron bremsstrahlung, and pair annihilation.

\section{\label{sec_2}Particle Sampling}
\subsection{\label{sec:Isotropic Primary Flux}True Distribution of Cosmic Ray Primary}
\par We consider a population of primary CR particles of species $i$, each described by a set of initial parameters $\vec{x}_i$ as defined in Eq.~(\ref{eq:initial parameters}). The physical distribution of these initial parameters, $\frac{\mathrm{d}N_{i}}{\mathrm{d}\vec{x}_i}$, is assumed to reflect an isotropic flux entering the initialization sphere. Under such conditions, the independent parameter distributions are given by:
\begin{equation}
    \begin{cases}
        \frac{\mathrm{d}N_{i}}{\mathrm{d}\delta_i} \propto \sin\delta_i, & \delta_i\in[0,\pi] \\
        \frac{\mathrm{d}N_{i}}{\mathrm{d}\lambda_i}\propto \text{const.}, & \lambda_i\in[0,2\pi] \\
        \frac{\mathrm{d}N_{i}}{\mathrm{d}\theta_i} \propto \cos\theta_i \sin\theta_i, & \theta_i\in[0,\frac{\pi}{2}] \\
        \frac{\mathrm{d}N_{i}}{\mathrm{d}\phi_i}\propto \text{const.}, & \phi_i\in[0,2\pi] \\
        \frac{\mathrm{d}N_{i}}{\mathrm{d}E_i}\propto J_{i}(E_i), & E_i\in[E_{\min},E_{\max}]
    \end{cases}
\end{equation}
where the lower and upper primary kinetic energy (per nucleon) bounds considered in this simulation are $E_{\min} = 1~\text{GeV}$ and $E_{\max} = 1000~\text{GeV}$, respectively. We have tested that primaries below 1 GeV contribute less than $0.1\%$ of the $\gamma$-ray flux recorded at the detection sphere in the $0.1–100~\text{GeV}$ range.

\subsection{\label{sec:Injection Distribution}Importance Sampling}
\par Sampling directly from this true physical distribution is highly computationally inefficient. The vast majority of CR primaries sampled in this way do not contribute to the generation of Earth-limb $\gamma$-rays; in particular, observable $\gamma$-ray production comes from a narrow angular window of $\theta_i$. Therefore, we preferentially sample high-yield regions of $\vec{x}_i$. The simulation outputs are then weighted to correct for the sampling bias.

\par For the primary kinetic energy $E_i$, we sample from a log-uniform distribution:
\begin{equation}
     p_{\text{inj}}(E_i)=\frac{1}{E_i\ln(E_{\max}/E_{\min})}, \quad E_i\in[E_{\min},E_{\max}].
     \label{eq:energy_inj}
\end{equation}

\par
\begin{figure}[t]
    \centering
    \includegraphics[width=\linewidth]{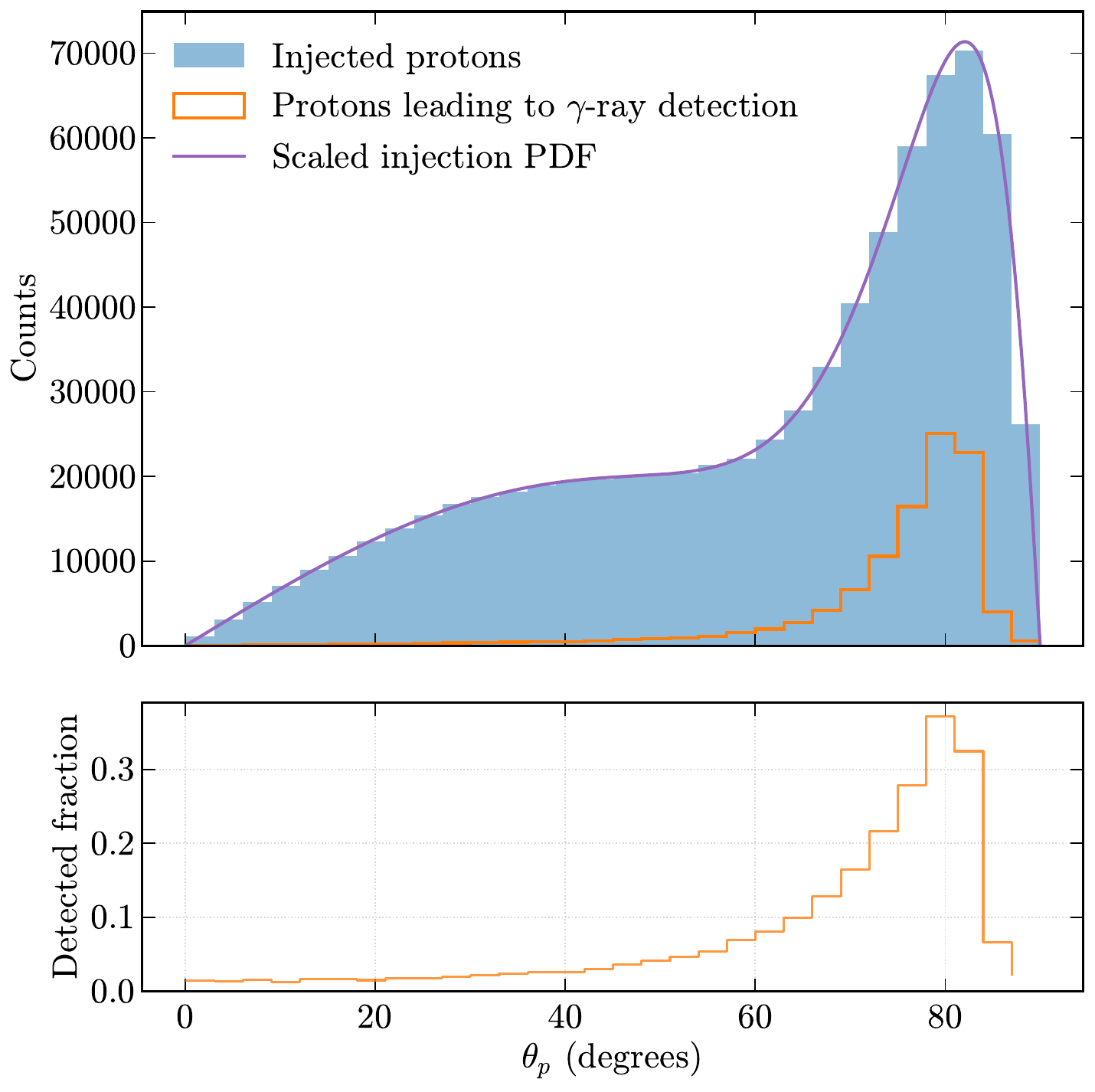}
    \caption{
    The upper panel shows the number of injected protons that lead to observable $\gamma$-rays on detection sphere versus the injection nadir angle $\theta_p$ (orange line), compared with the total number of injected protons (blue histogram). This is obtained from injecting $750000$ protons, drawn from injection PDF described in Eq.~(\ref{eq:energy_inj}) and Eq.~(\ref{eq:theta_inj}), into simulation using input parameters corresponding to $00:00$ UTC on 12th June 2008. The injection PDF in $\theta_p$ (Eq.~(\ref{eq:theta_inj})) is scaled to match the normalization of the blue histogram (purple line). The bottom panel shows the fraction of injected protons per bin that yield detectable $\gamma$-rays.
    }
    \label{fig:injection_pdf}
\end{figure}

 For the nadir angle $\theta_i$, Fig.~\ref{fig:injection_pdf} indicate that the majority of the CR primaries that lead to observable $\gamma$-rays cluster near $\theta_i\sim1.44~\text{rad}$ ($82.5^\circ$). To ensure sufficient simulation statistics, we choose the injection distribution to be a mixture of a sharp Beta distribution peaked at $\theta_i\sim1.44~\text{rad}$ ($82.5^\circ$) ($\alpha=13.3$ and $\beta=2.11$) and a Lambertian distribution ($\frac{\mathrm{d}N_{i}}{\mathrm{d}\theta_i} \propto \cos\theta_i \sin\theta_i$):
\begin{align}
    p_{\text{inj}}(\theta_i) = & \; \omega \frac{1}{B(\alpha,\beta)(\frac{\pi}{2})^{\alpha+\beta-1}} \left[ \theta_i^{\alpha-1} \left(\frac{\pi}{2}-\theta_i\right)^{\beta-1} \right] \nonumber \\
    & + (1-\omega) 2\sin{\theta_i}\cos{\theta_i}, \quad \theta_i\in\left[0,\frac{\pi}{2}\right]
    \label{eq:theta_inj}
\end{align}
where $B(\alpha,\beta)$ denotes the beta function, and the mixture weight is chosen to be $\omega=0.5$. Retaining the Lambertian component is to make sure that the parameter space outside the high-yield region remains sufficiently sampled to ensure statistical robustness. $p_{\text{inj}}(\theta_i)$ and its effect on the $\gamma$-ray hit statistics is shown in Fig.~\ref{fig:injection_pdf} for reference. In practice, this very choice of $p_{\text{inj}}(\theta_i)$ roughly boost the statistics by a factor of $2-10$, depending on the energy range.

\subsection{\label{sec:Flux Calculation}Differential Flux Calculation}
\par Consider a general differential property $Q$ (e.g., energy) of the escaping secondary $\gamma$-rays. Assuming that $\frac{\mathrm{d}N_i(\vec{x}_i)}{\mathrm{d}\vec{x}_i\,\mathrm{d}t}$ is time-independent, the differential flux $\frac{\mathrm{d}N_{\gamma}(Q)}{\mathrm{d}Q\,\mathrm{d}t}$ is given by integrating secondary $\gamma$-ray yield $\frac{\mathrm{d}N_\gamma(Q,\vec{x_i})}{\mathrm{d}Q}$ over $\vec{x}_i$:
\begin{equation}
    \frac{\mathrm{d}N_{\gamma}(Q)}{\mathrm{d}Q\,\mathrm{d}t} = \sum_i \int \frac{\mathrm{d}N_\gamma(Q, \vec{x}_i)}{\mathrm{d}Q} \frac{\mathrm{d}N_i(\vec{x}_i)}{\mathrm{d}\vec{x}_i\,\mathrm{d}t} \, \mathrm{d}\vec{x}_i.
    \label{eq:Differential_flux_1}
\end{equation}

\par In practice, the injection parameters of $i$-th CR species $\vec{x_i}$ are sampled discretely with $N_{\text{inj},i}$ samples from $p_{\text{inj}}(\vec{x_i})$, $\{^j\vec{x_i}\}$, for $j\in[1,N_{\text{inj},i}]$. We estimate the integral in Eq.~(\ref{eq:Differential_flux_1}) with a discrete sum over PDF samples:

\begin{equation}
    \frac{\mathrm{d}N_{\gamma}(Q)}{\mathrm{d}Q\,\mathrm{d}t} = \sum_i \frac{1}{N_{\text{inj},i}} \sum_{j=1}^{N_{\text{inj}, i}} \frac{\mathrm{d}N_\gamma(Q, ^j\vec{x}_i)}{\mathrm{d}Q} \frac{\mathrm{d}N_i(^j\vec{x}_i)}{\mathrm{d}\vec{x}_i\,\mathrm{d}t} \frac{1}{p_{\text{inj}}(^j\vec{x}_i)}.
    \label{eq:Differential_flux_2}
\end{equation}

\par We can relate the quantity $\frac{\mathrm{d}N_i(\vec{x_i})}{\mathrm{d}\vec{x_i}\,\mathrm{d}t}$ to $J_{i}=\frac{\mathrm{d}N_i}{\mathrm{d}A\,\mathrm{d}\Omega\,\mathrm{d}E_i\,\mathrm{d}t}$ in Eq.~(\ref{eq:solar_modulation}):
\begin{equation}
    \frac{\mathrm{d}N_{i}(\vec{x_i},t)}{\mathrm{d}\vec{x_i}\,\mathrm{d}t}=J_{i}|\mathcal{J}|,
\end{equation}
where $|\mathcal{J}|=\frac{\mathrm{d}A\,\mathrm{d}\Omega\,\mathrm{d}E_i}{\mathrm{d}\vec{x_i}}$ is the Jacobian determinant of transformation between $\vec{x_i}$ and the phase-space volume element $(A,\Omega,E_i)$.

\par For a spherical initialization surface of radius $R_\text{ini}$, the differential area element orthogonal to the incoming particle direction is $\mathrm{d}A = \cos{\theta_i} R_{\text{ini}}^2 \sin{\delta_i} \, \mathrm{d}\delta_i \, \mathrm{d}\lambda_i$, and the solid angle element is $\mathrm{d}\Omega = \sin{\theta_i} \, \mathrm{d}\theta_i \, \mathrm{d}\phi_i$. Hence, the Jacobian determinant is equal to:
\begin{equation}
    |\mathcal{J}| = R_{\text{ini}}^2 \sin{\delta_i} \sin{\theta_i} \cos{\theta_i}.
\end{equation}

Therefore, Eq.~(\ref{eq:Differential_flux_2}) can be written as:
\begin{equation}
    \frac{\mathrm{d}N_{\gamma}(Q)}{\mathrm{d}Q\,\mathrm{d}t} = \sum_i \frac{1}{N_{\text{inj},i}} \sum_{j=1}^{N_{\text{inj},i}} \frac{\mathrm{d}N_\gamma(Q, ^j\vec{x}_i)}{\mathrm{d}Q}w(^j\vec{x}_i),
    \label{eq:Differential_flux_3}
\end{equation}
where $w(^j\vec{x}_i)$ is the weight defined as:
\begin{equation}
    w(^j\vec{x}_i)=\frac{R_{\text{ini}}^2 \sin{^j\delta_i} \sin{^j\theta_i} \cos{^j\theta_i}}{p_{\text{inj}}(^j\vec{x}_i)}J_{i}(^jE_i).
    \label{eq:weight}
\end{equation}

\par In practice, we calculate the differential flux over discrete bins of $Q$. For a bin of width $\Delta Q$ centered at $Q$, let $\Delta N_\gamma(Q, ^j\vec{x}_i)$ be the number of secondary $\gamma$-ray generated by the injected CR particle with initial parameter $^j\vec{x}_i$, the differential flux is evaluated as:
\begin{equation}
    \frac{\mathrm{d}N_{\gamma}(Q)}{\mathrm{d}Q\,\mathrm{d}t} = \sum_i \frac{1}{N_{\text{inj},i}} \sum_{j=1}^{N_{\text{inj},i}} \frac{\Delta N_\gamma(Q, ^j\vec{x}_i)}{\Delta Q}w(^j\vec{x}_i).
    \label{eq:Differential_flux_4}
\end{equation}

\par Assuming that each CR primaries are independent of each other, and the number of $\gamma$-ray $\Delta N_\gamma(Q, ^j\vec{x}_i)$ produced from each primary follows the Poisson distribution with mean equal to its realized value, the error estimate of the differential flux $\sigma$ is given by:
\begin{equation}
    \sigma^2 = \sum_i \frac{1}{N_{\text{inj},i}^2} \sum_{j=1}^{N_{\text{inj},i}} \Delta N_\gamma(Q, ^j\vec{x}_i)\left[\frac{w(^j\vec{x}_i)}{\Delta Q}\right]^2.
    \label{eq:Differential_flux_err}
\end{equation}

\section{\label{sec_3} Reproducing \textsc{Fermi-LAT} Observations}
\par
\begin{figure*}[t]
    \centering
    \includegraphics[width=\linewidth]{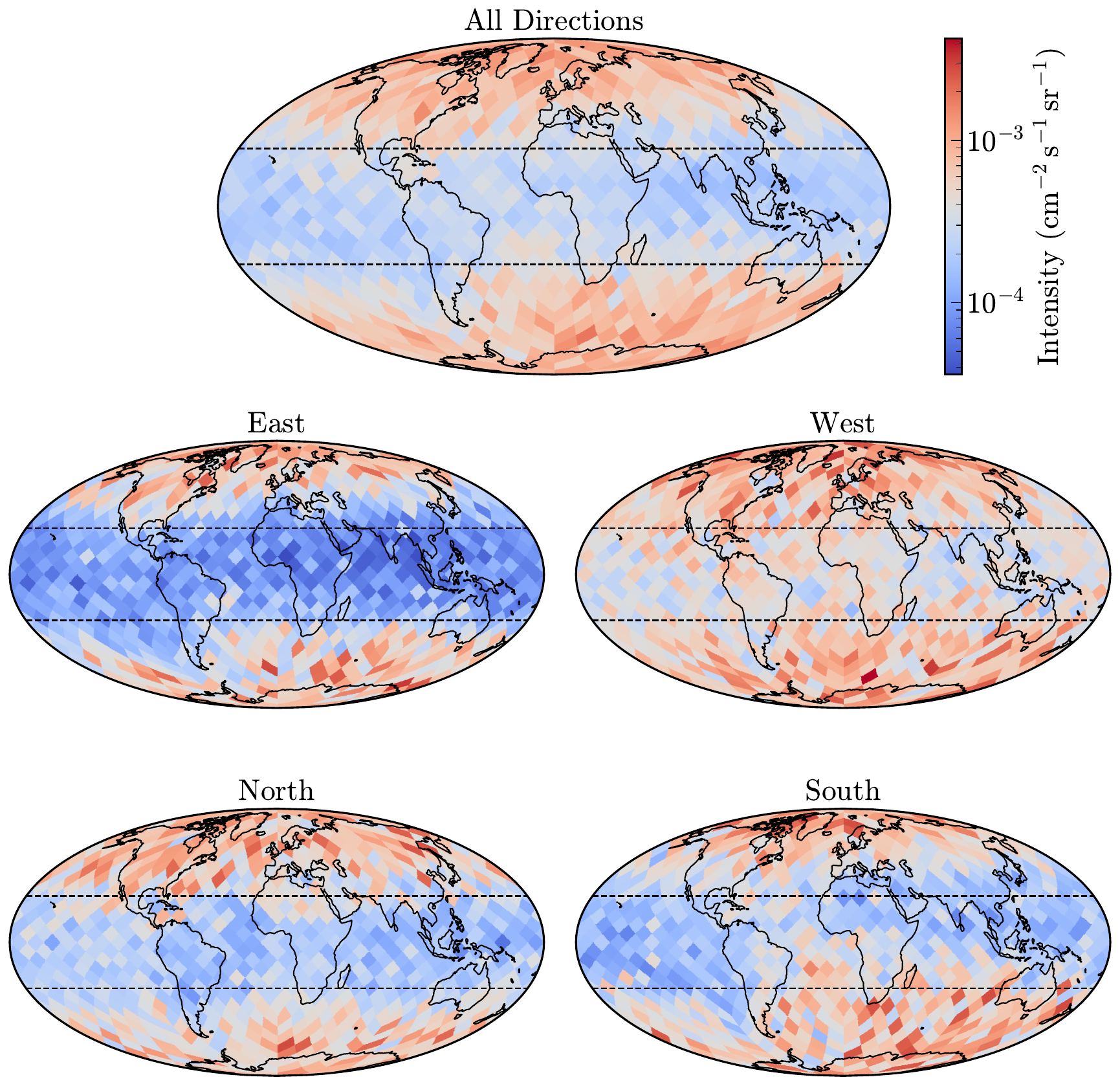}
    \caption{The geographical variation of simulated $\gamma$-ray intensity within the energy range of $0.2-30~\text{GeV}$ arriving from the nadir angle range of $60^\circ<\theta_\gamma < 75^\circ$ at \textsc{Fermi-LAT}'s altitude of $h_s\approx 565~\text{km}$. The top panel shows the $\gamma$-ray intensity averaged over all incoming directions, the bottom four panels show that arriving from the east ($45^\circ<\phi_\gamma<135^\circ$), the west ($225^\circ<\phi_\gamma<315^\circ$), the north ($0^\circ<\phi_\gamma<45^\circ$ and $315^\circ<\phi_\gamma<360^\circ$), and the south ($135^\circ<\phi_\gamma<225^\circ$). The black dashed lines mark latitudes of $\pm25.5^\circ$, which bound the \textsc{Fermi-LAT} orbit. The intensity maps are constructed by partitioning the spherical surface into 768 equal solid angle pixels using \textsc{healpy}~\cite{Zonca_2019, Gorski_2005}.}
    \label{fig:intensity map}
\end{figure*}

 To validate our simulation, we compare the simulated results with Earth-limb $\gamma$-ray observations from the \textsc{Fermi-LAT} between June and September 2008~\cite{Abdo_2009}. During this period, the orbit of the Fermi spacecraft is at an altitude of $\sim565~\text{km}$ with an inclination of $25.5^\circ$~\cite{Atwood_2009}. We inject $750000$ protons and $\alpha$-particles each, and run the simulation using input parameters corresponding to $00:00$ UTC on 12th June 2008 (See Appendix~\ref{sec:Simulation Input Parameters}), and select the $\gamma$-ray flux received at the same orbital altitude and inclination for comparison. The geographical variation of the $\gamma$-ray intensity calculated from this simulation is shown in Fig.~\ref{fig:intensity map}.

% Possible source of error
\par We note two caveats with respect to the satellite dataset. First, \textsc{Fermi-LAT} does not take data inside the South Atlantic Anomaly (SAA)~\cite{Atwood_2009}, but we do not mask the SAA region in our analysis. However, we expect that the inclusion of SAA region would only result in a negligible difference, since the $\gamma$-ray intensity in the concerned energy range in SAA region is similar to that in the region of same latitude (See Fig.~\ref{fig:intensity map}). Second, the inclined orbit of the spacecraft introduces non-uniform exposure across different geographic locations. In particular, the spacecraft could spend more time near its orbital turning latitudes ($\pm 25.5^\circ$), biasing the observations toward higher latitudes. In this work, we do not apply exposure weighting to the simulated flux but instead assume a uniform exposure within the orbit. Nevertheless, we expect that this should not introduce a major systematic error, since the simulated $\gamma$-ray intensity from all directions shows only little geographic variation within the \textsc{Fermi-LAT} orbit range (see Fig.~\ref{fig:intensity map}).

\subsection{\label{sec:Energy Spectrum}Energy Spectrum}
% Energy spectrum
\par
\begin{figure}[t]
    \centering
    \includegraphics[width=\linewidth]{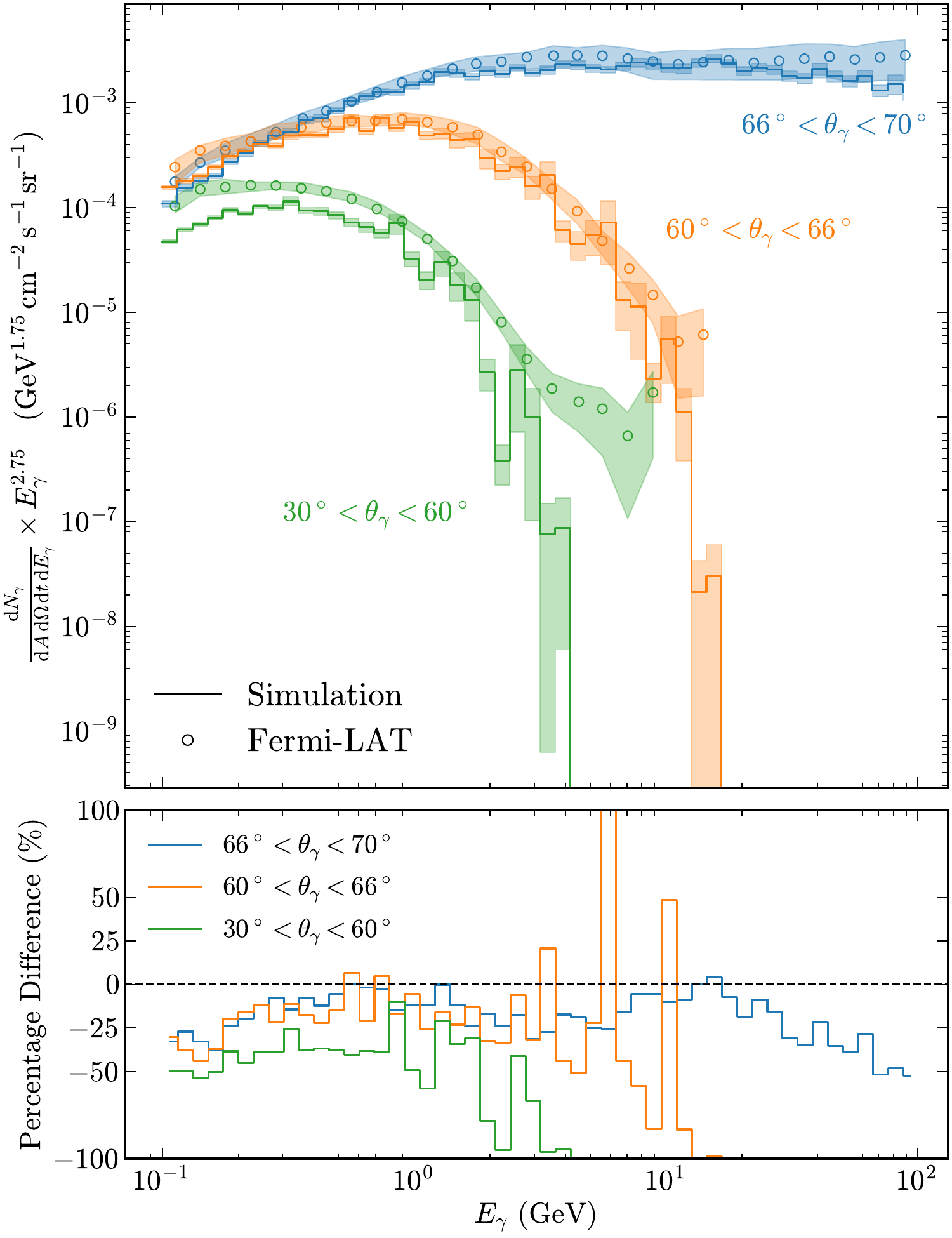}
    \caption{The upper panel shows the differential energy spectrum of atmospheric $\gamma$-rays for different nadir angle ($\theta_\gamma$) bands, multiplied by $E_{\gamma}^{2.75}$. The simulation results (solid lines) are compared with observational data from the \textsc{Fermi-LAT}~\cite{Abdo_2009}. Shaded bands represent the combined error (statistical and systematic) for \textsc{Fermi-LAT} observation data and statistical error for the simulation flux. The lower panel shows the percentage difference between the simulated differential energy spectrum $\frac{\mathrm{d}N_\gamma (E)}{\mathrm{d}A\,\mathrm{d}\Omega\,\mathrm{d}t\,\mathrm{d}E_\gamma}$ (from the upper panel) and \textsc{Fermi-LAT} observational data~\cite{Abdo_2009}, calculated relative to the observed flux values.
    }
    \label{fig:energy spectrum}
\end{figure}

 Fig.~\ref{fig:energy spectrum} shows the simulated differential energy spectrum of Earth-limb $\gamma$-rays arriving from nadir angles in the range $66^\circ<\theta_\gamma<70^\circ$ (see the definition of nadir angle $\theta_\gamma$ in Fig.~\ref{fig:angle_def}), along with $\gamma$-rays coming from smaller nadir angles. The differential energy spectra are calculated using Eq.~(\ref{eq:Differential_flux_4}), by setting the general quantity $Q$ to be the energy of $\gamma$-rays $E_\gamma$, and then divided by the effective area and solid angle of detection (See Appendix~\ref{sec:Energy Spectrum (app)} for exact formula). We are able to reproduce the general spectral shape across all evaluated nadir angle intervals. Overall, the simulated intensity at Earth-limb ($66^\circ<\theta_\gamma<70^\circ$) and at $60^\circ<\theta_\gamma<66^\circ$ agrees with observations within uncertainties. However, the agreement worsens slightly at smaller nadir angles ($30^\circ<\theta_\gamma<60^\circ$), where the simulation underpredicts the observation by roughly $50\%$. The exact cause of this systematic discrepancy is unknown, but we have performed some checks to eliminate some of the possible causes of the discrepancy. 

% Checks
\par
\begin{figure}[t]
    \centering
    \includegraphics[width=\linewidth]{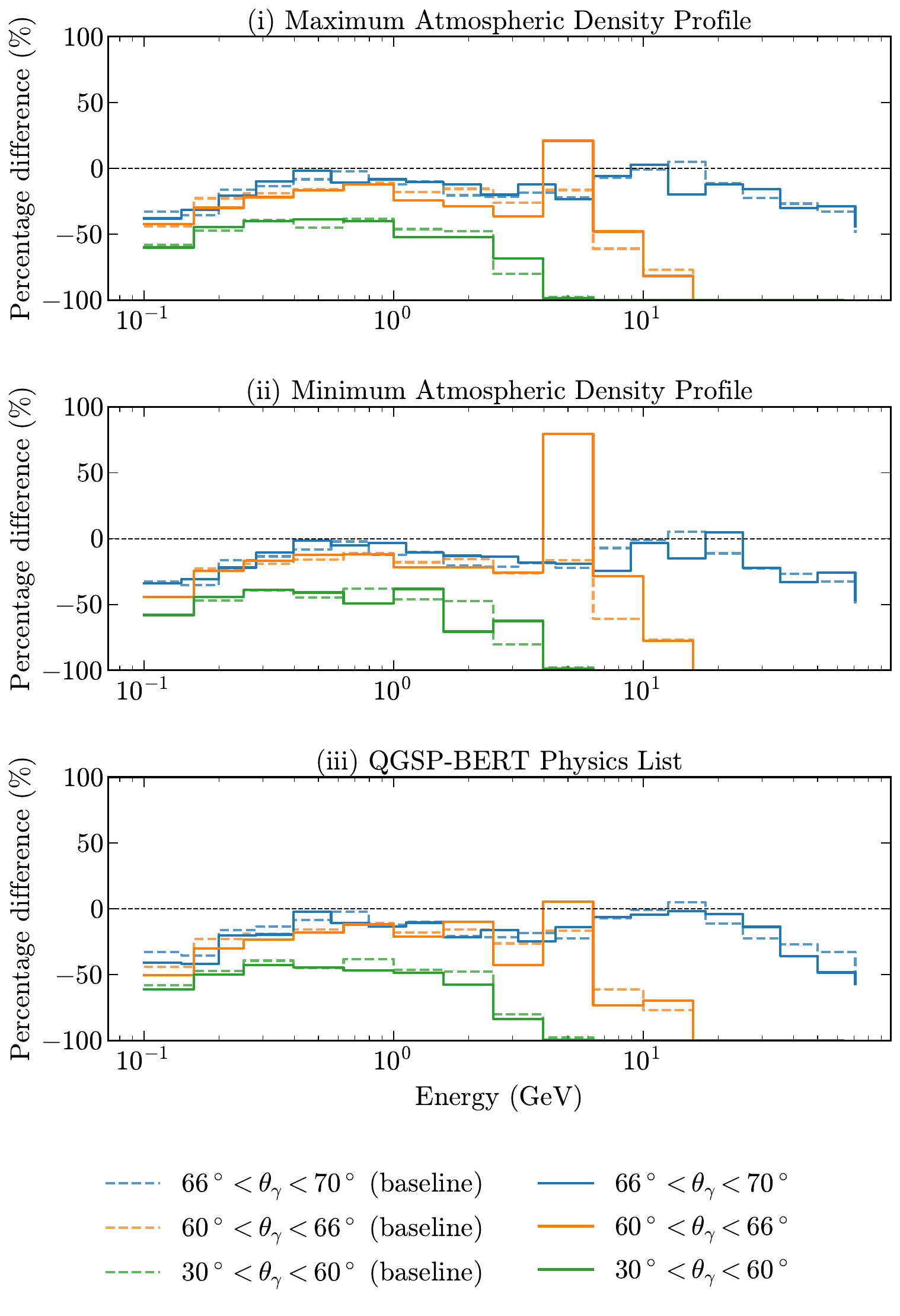}
    \caption{Percentage differences relative to the $\gamma$-ray spectrum $\frac{\mathrm{d}N_\gamma (E)}{\mathrm{d}A\,\mathrm{d}\Omega\,\mathrm{d}t\,\mathrm{d}E_\gamma}$ from \textsc{Fermi-LAT} observation~\cite{Abdo_2009} for: (i)~simulation using the maximum atmospheric density profile, (ii)~simulation using the minimum atmospheric density profile, (iii)~simulation using the \textsc{QGSP\_BERT} physics list. The percentage difference for baseline simulation is also shown as dashed lines for reference. In all panels, the percentage difference is calculated as $(X-X_{\text{obs}})/X_{\text{obs}}$, where $X$ denotes the simulation spectrum and $X_{\text{obs}}$ denotes the \textsc{Fermi-LAT} observation.}
    \label{fig:checks}
\end{figure}

  First, since the \textsc{Fermi-LAT} data analyzed in~\cite{Abdo_2009} were taken over the period from June to September 2008, we check whether temporal variations in atmospheric density over this period could affect the $\gamma$-ray spectrum substantially. We run two additional simulations using the maximum and minimum density values between 1st June and 30 September 2008 calculated from \textsc{NRLMSIS2.0}~\cite{Emmert_2020}, for all atmospheric species and across all the grid points. Panels (i) and (ii) of Fig.~\ref{fig:checks} show the percentage differences between the $\gamma$-ray spectra from these two simulations and the \text{Fermi-LAT} observation. The results show little change compared to the baseline percentage difference, and the underestimation of $\gamma$-ray intensity at $30^\circ<\theta_\gamma<60^\circ$ remains at $\sim 50\%$. Second, we replace the \textsc{FTFP\_BERT} hadronic interaction model with \textsc{QGSP\_BERT} physics list~\cite{Geant4_FTFP_BERT}. Panel (iii) of Fig.~\ref{fig:checks} shows that this produces only an insignificant change in $\gamma$-ray spectrum. Neither of these checks shifts the spectrum enough to explain the $\sim 50\%$ discrepancy at $30^\circ < \theta_\gamma < 60^\circ$.

\par At high energies ($\gtrsim 1~\text{GeV}$ for $30^\circ < \theta_\gamma < 60^\circ$ and $\gtrsim 5~\text{GeV}$ for $60^\circ < \theta_\gamma < 66^\circ$), the simulated spectrum in Fig.~\ref{fig:energy spectrum} shows of fluctuations due to low event counts. Moreover, the statistical uncertainties are underestimated because correlations among secondary $\gamma$-rays produced from the same primary CR particle are neglected. We also record a sharp drop-off in the simulated spectrum at $\sim3~\text{GeV}$ for $30^\circ<\theta_\gamma<60^\circ$ and $\sim 10~\text{GeV}$ for $60^\circ<\theta_\gamma<66^\circ$, compared to the \textsc{Fermi-LAT} data. The combination of fluctuations due to low simulation statistics and the detector background contamination could be the source of discrepancies seen at high energies.

% Production Mechanism
\par
\begin{figure}[t]
    \centering
    \includegraphics[width=\linewidth]{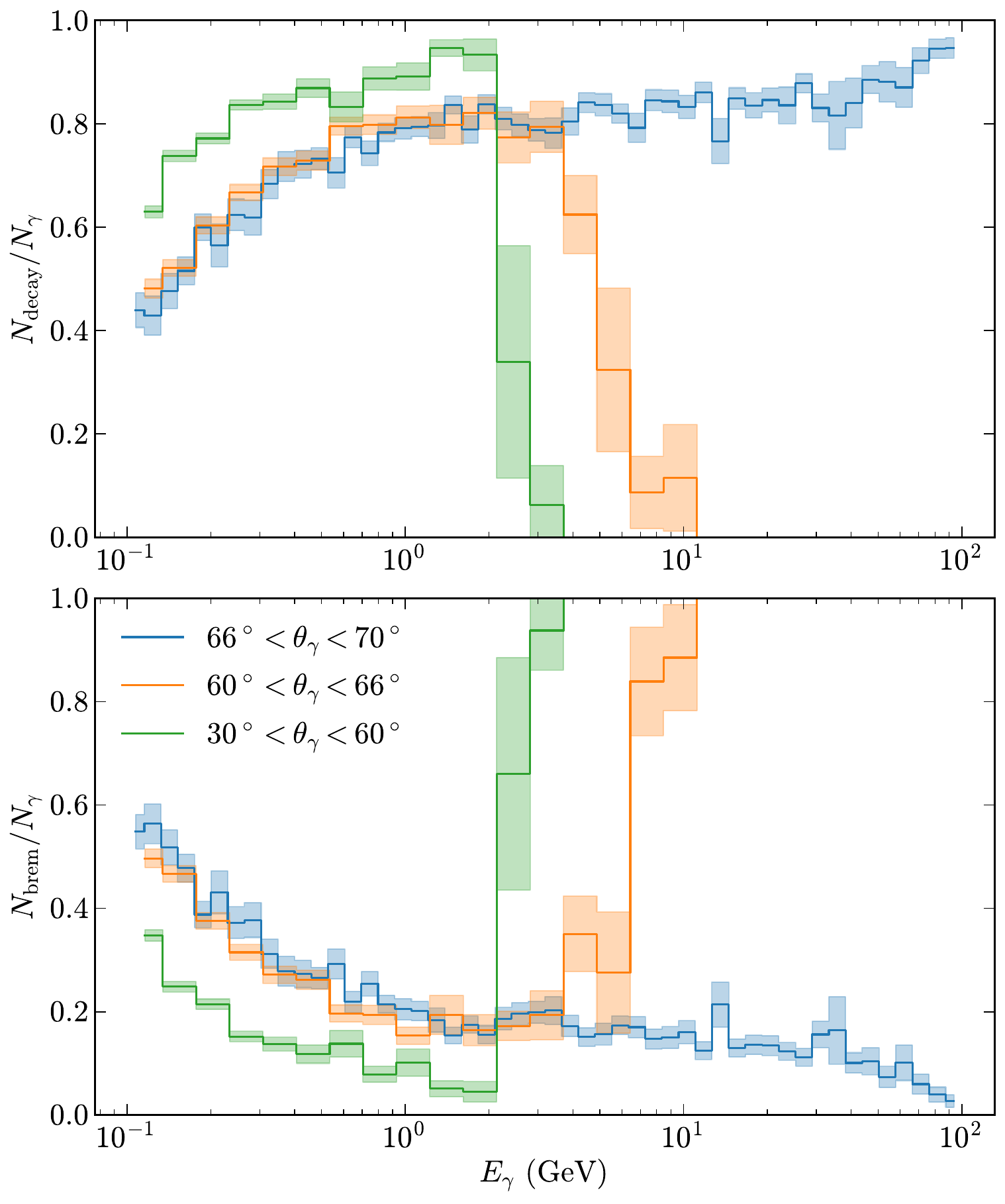}
    \caption{Fractional contributions of production processes to the total atmospheric $\gamma$-ray intensity across different nadir angle ($\theta_\gamma$) intervals defined in Fig.~\ref{fig:energy spectrum}. The upper panel shows the fractional contribution from neutral pion and kaon decays $N_\text{decay}/N_\gamma$, while the lower panel shows that from electron and positron bremsstrahlung $N_\text{brem}/N_\gamma$.
    }
    \label{fig:production mechanism}
\end{figure}

 The atmospheric $\gamma$-rays are known to be mainly produced through two channels: decay of neutral pions and kaons, and Bremsstrahlung of electrons and positrons~\cite{Abdo_2009}. Fig~\ref{fig:production mechanism} shows the relative contributions of neutral pion and kaon decays ($N_\text{decay}/N_\gamma$) and bremsstrahlung ($N_\text{brem}/N_\gamma$) to the atmospheric $\gamma$-ray intensity in different nadir angle ($\theta_\gamma$) intervals. The simulation confirms that atmospheric $\gamma$-ray production is heavily dominated by hadronic decays in the GeV energy regime, while the Bremsstrahlung starts to become significant below $0.1~\text{GeV}$.

\subsection{\label{sec:Angular Distribution}Angular Distribution}
% East West Effect
\par
\begin{figure*}[t]
    \centering
    \includegraphics[width=\linewidth]{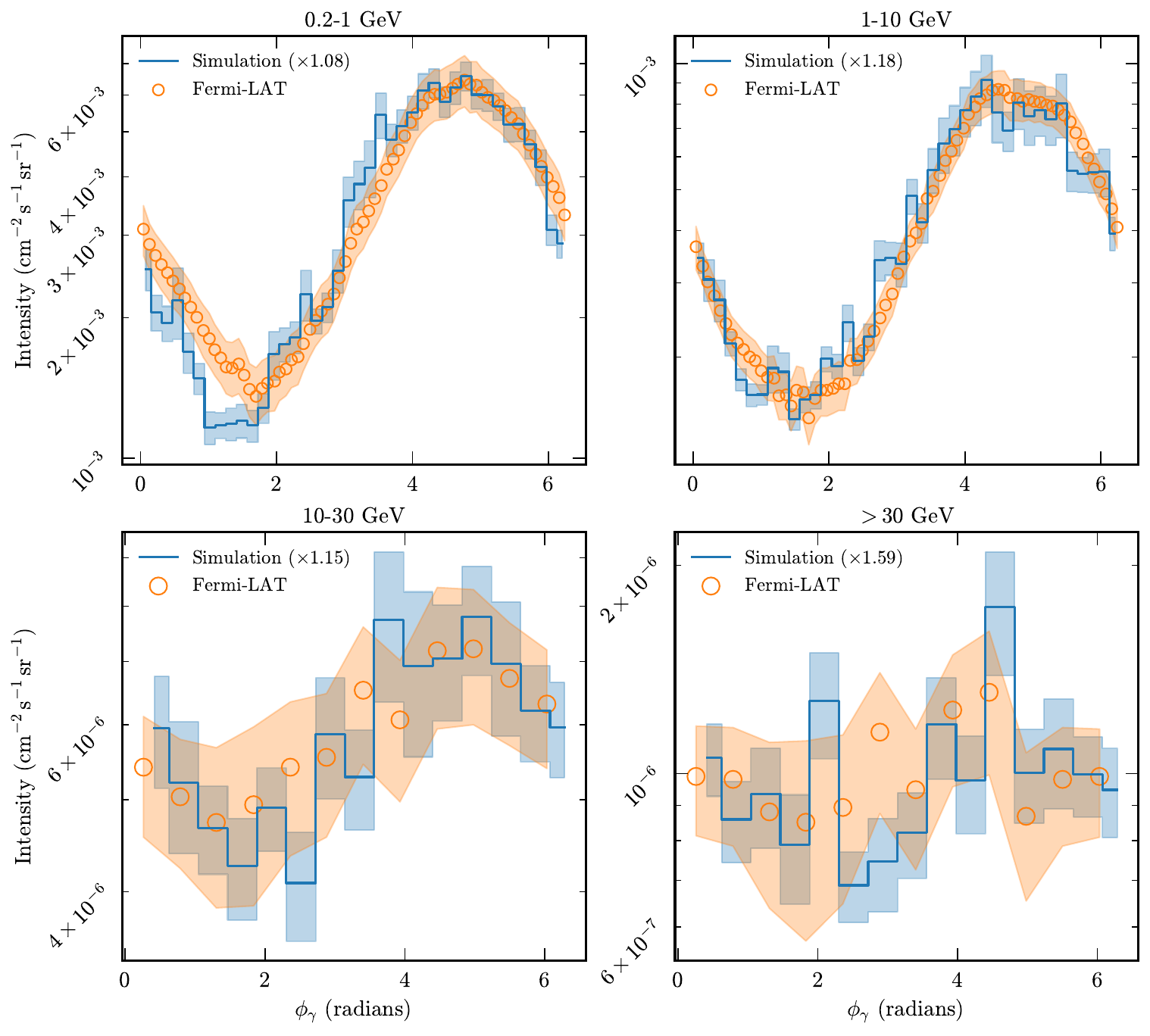}
    \caption{Earth-limb $\gamma$-ray intensity ($60^\circ<\theta_\gamma<75^\circ$) as a function of azimuthal angle $\phi_\gamma$ about the nadir direction across four energy intervals. Simulated intensity (solid blue lines) are compared against the \textsc{Fermi-LAT} observation (orange dots)~\cite{Abdo_2009}. Shaded bands show the combined error (statistical and systematic) for \textsc{Fermi-LAT} observation data and statistical error for the simulation flux. The simulated intensities are scaled to match the normalization of the observed intensity.}
    \label{fig:east west eff}
\end{figure*}

 Fig.~\ref{fig:east west eff} shows the simulated $\gamma$-ray intensity against azimuthal angle $\phi_\gamma$ about the nadir direction (see the definition of $\phi_\gamma$ in Fig.~\ref{fig:angle_def}) across different energy intervals, compared alongside the \textsc{Fermi-LAT} data. The simulated intensity matches with the observed one well, differing only by an overall normalization factor. To quantify this modulation, we use the east-west asymmetry $A$ defined in~\cite{Futagami_1999}:
\begin{equation}
    A=\frac{N_E-N_W}{N_E+N_W},
    \label{eq: east-west asymmetry}
\end{equation}
where $N_E$ ($N_W$) denotes the number of events traveling eastward (westward). We define eastward-going events as the $\gamma$-rays coming from the azimuthal angle $180^\circ<\phi_\gamma<360^\circ$ and westward-going events as those coming from $0^\circ<\phi_\gamma<180^\circ$. The calculated values of $A$ for both the simulation and the \textsc{Fermi-LAT} observation are tabulated in Table~\ref{tab:asymmetry}. The asymmetries are broadly consistent, although the lowest-energy band differs by approximately $2.5$ combined standard deviations.

\begin{table}[hbt!]
    \centering
    \small % or \scriptsize for even smaller text
    \begin{tabular}{lcc}
    \hline
    \hline
    Energy bins & Simulation & \textsc{Fermi-LAT} \\
    \hline
    \hline
    $0.2-1~\text{GeV}$ & $0.474\pm0.012$ & $0.431\pm 0.012$ \\
    $1-10~\text{GeV}$ & $0.488\pm0.015$ & $0.511\pm 0.010$ \\
    $10-30~\text{GeV}$ & $0.157\pm0.038$ & $0.126\pm 0.048$ \\
    $>30~\text{GeV}$ & $0.103\pm0.045$ & $0.049\pm 0.066$ \\
    \hline
    \hline
    \end{tabular}
    \caption{East-west asymmetry $A$ (defined in Eq.~(\ref{eq: east-west asymmetry})) for the simulation results and the \textsc{Fermi-LAT} observation data~\cite{Abdo_2009}. }
    \label{tab:asymmetry}
\end{table}

% Nadir angle distribution
\par
\begin{figure*}[t]
    \centering
    \includegraphics[width=\linewidth]{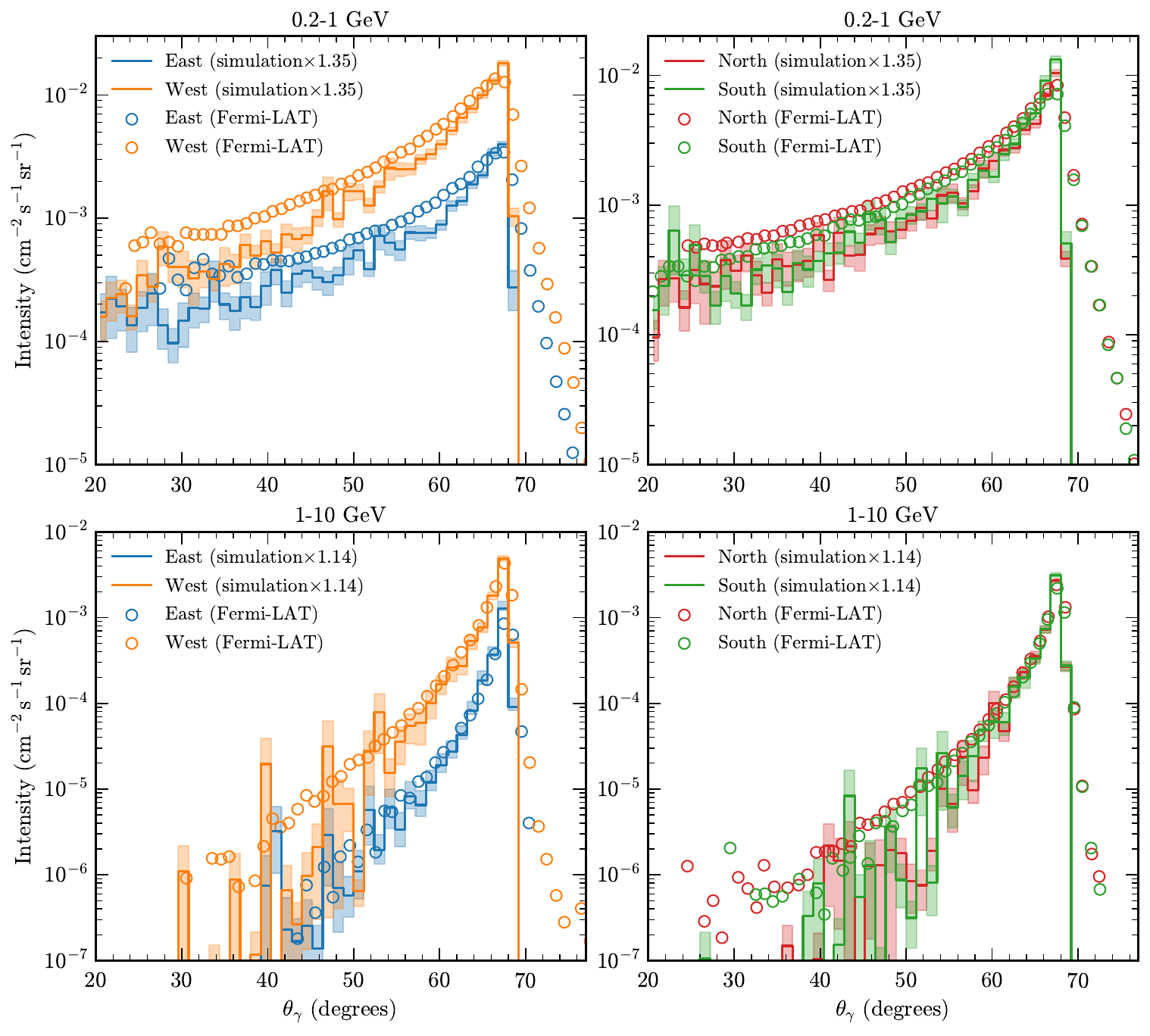}
    \caption{The nadir angle distribution of atmospheric $\gamma$-rays, divided into four $90^\circ$ azimuthal segments centered on the cardinal directions. The simulated intensities (solid lines) are compared against \textsc{Fermi-LAT} observation data~\cite{Abdo_2009} on the same plot. The simulated intensity are scaled to match the normalization of the observed intensity. }
    \label{fig:nadir angle}
\end{figure*}

 Fig.~\ref{fig:nadir angle} illustrates the nadir angle ($\theta_\gamma$) distribution separated into four $90^\circ$ azimuthal angle quadrants centered on the cardinal directions (North, East, South, and West). The $\gamma$-ray intensity peaked sharply at $\sim67^\circ$, which corresponds to the nadir angle towards the Earth's horizon from \textsc{Fermi-LAT}'s orbital altitude of $565~\text{km}$. In all panels of Fig.~\ref{fig:nadir angle}, the nadir angle distribution from observation has a broader peak than that from simulation. This is likely the smearing effect due to the angular resolution from \textsc{Fermi-LAT} observation. Aside from this instrumental smearing and an overall normalization offset, the simulated nadir angle distribution agrees with the observation.

\section{\label{sec_4} Geomagnetic Shielding Effect during Storm Period}
% What is geomagnetic storm?
\par A geomagnetic storm is defined by the formation of an enhanced ring current of ions and electrons located between $2-7$ $R_E$, which produces a magnetic field disturbance in the opposite direction to the Earth's dipole field~\cite{Gonzalez_1994}. Geomagnetic storms are usually caused by coronal mass ejections (CMEs) and corotating interaction regions (CIRs). The intensity of a geomagnetic storm is usually characterized by the disturbance storm time (Dst) index or SYM-H index, which quantify the symmetric ring current intensity~\cite{Iyemori_1990, Gonzalez_1994}. Geomagnetic storm can be classified using the minimum value of SYM-H index during the storm: moderate ($-100<\text{SYM-H}<-50$), intense ($-250<\text{SYM-H}<-100$), and superstorm ($\text{SYM-H}<-250$)~\cite{Long_2022}.

% How can it affect atmospheric gamma ray?
% 1) high energy particle from the sun, 2) Forbush decrease, 3) Geomagnetic Shielding Effect
\par In general, geomagnetic storms can potentially modulate the atmospheric $\gamma$-ray fluxes in three main ways. Firstly, the geomagnetic storms could cause the solar energetic particle (SEP) events, which inject high energy particles up to several GeV into the atmosphere, producing additional $\gamma$-rays through showers. Secondly, CMEs could enhance the interplanetary magnetic field (IMF), which in turn leads to the short-term decreases in the GCRs fluxes~\cite{Arunbabu_2015}. This phenomenon is known as the Forbush decrease~\cite{Forbush_1937, Forbush_1938}. Lastly, the storm-time distortion of the geomagnetic field lowers the geomagnetic cutoff rigidities, effectively reduces the geomagnetic shielding effect, allowing additional lower-energy GCR particles into the atmosphere~\cite{Flückiger_1986, Adriani_2016}. In this work, we isolate the third mechanism to study how weakening of geomagnetic shielding in storm-time alters atmospheric $\gamma$-ray fluxes. Evaluating this effect independently establishes a baseline for measuring the other two effects in future analyses.

% Simulation Set up
\par We choose to simulate the geomagnetic storm of 16-17 July 2004, which has a minimum value of the SYM-H index reaching $-92$. The external magnetic field model, \textsc{TA16}, was shown in~\cite{Andreeva_2016} to be able to reproduce the observations reasonably well. For increasingly stronger storms, \textsc{TA16} progressively overestimates the nightside field depression~\cite{Andreeva_2016}. For this reason, the intense ($-250<\text{SYM-H}<-100$), and superstorm ($\text{SYM-H}<-250$) are not addressed in this work.  

\par \textsc{TA16} models the external field as a weighted sum of radial basis functions (RBF), whose node magnitude scales linear with the corrected $\text{SYM-H}$ index, $\langle \text{SYM-H}_c \rangle$, defined in~\cite{Andreeva_2016}. Therefore, to capture the extreme states of the storm, we conduct simulations at two snapshots: the main phase peak at $02:05$ UTC on 17th July 2004, corresponding to the minimum $\langle \text{SYM-H}_c \rangle$, and a pre-storm quiet time selected 48 hours prior to the peak. The input parameters for both time points are explicitly listed in Appendix~\ref{sec:Simulation Input Parameters}, and their temporal evolution is shown in Fig.~\ref{fig:magnetic_field_param}. In particular, we use the same primary CR spectrum for both simulations to isolate the effect of change in the geomagnetic field. We also expand our escape sphere to $15 R_E$ (the maximum region allowed by the magnetic field model) to capture the storm-time variations of the geomagnetic field over a larger spatial region.

% Simulation result
\par
\begin{figure}[t]
    \centering
    \includegraphics[width=\linewidth]{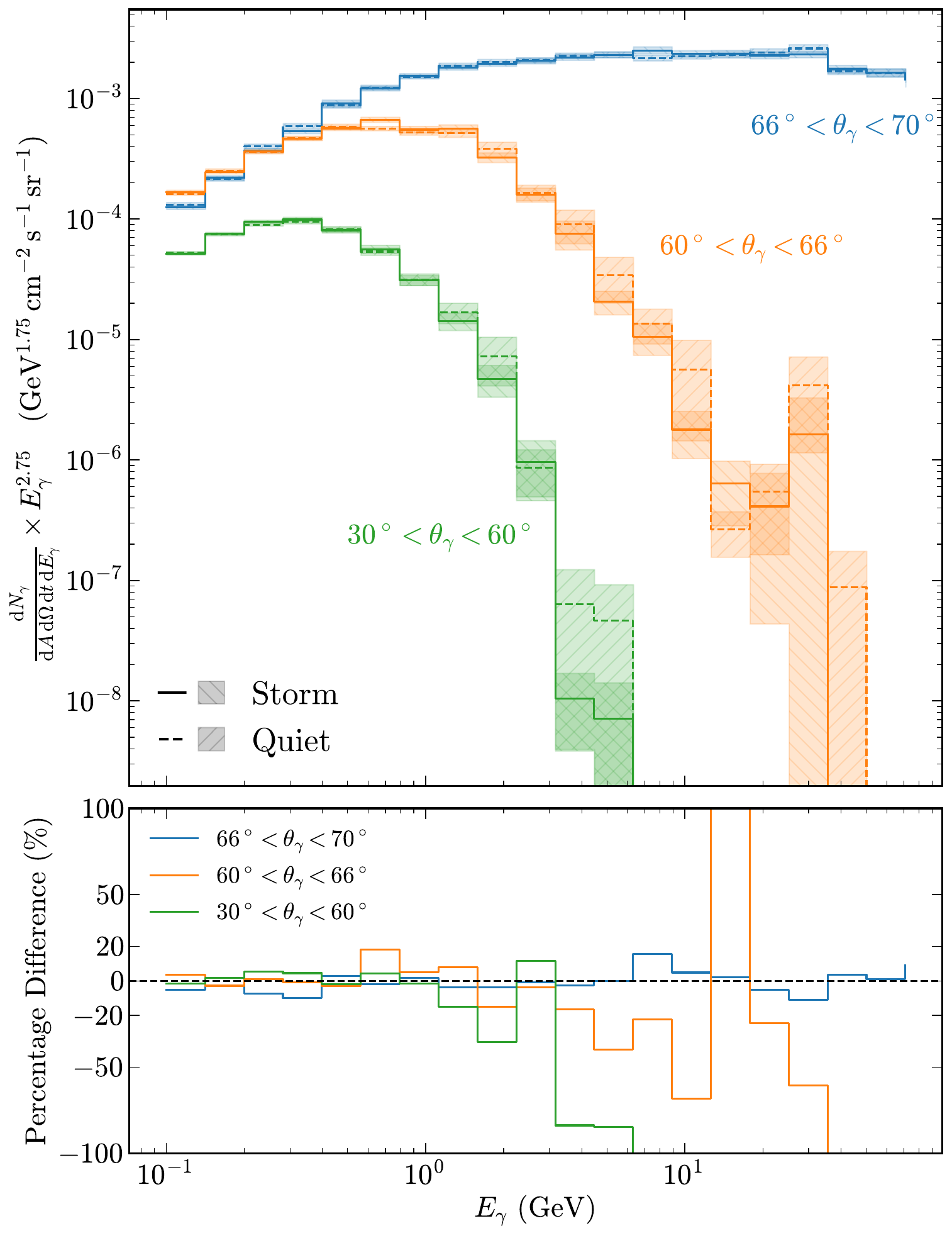}
    \caption{The upper panel shows the differential energy spectrum of atmospheric $\gamma$-rays across different nadir angle ($\theta_\gamma$) bands, multiplied by $E_{\gamma}^{2.75}$. Simulation results during main phase peak (solid lines) are compared with those during the pre-storm quiet time (dashed lines). The lower panel shows the percentage difference between the differential energy spectrum $\frac{\mathrm{d}N_\gamma (E)}{\mathrm{d}A\,\mathrm{d}\Omega\,\mathrm{d}t\,\mathrm{d}E_\gamma}$ at the main-phase peak and the pre-storm quiet period, calculated relative to the quiet-time.
    }
    \label{fig:storm variation}
\end{figure}

 We analyze the photons arriving at \textsc{Fermi-LAT}'s altitude of $h_s=565 ~\text{km}$ within the colatitude range of $[90^\circ-25.5^\circ, 90^\circ+25.5^\circ]$. Fig.~\ref{fig:storm variation} shows the energy spectrum and percentage change in the differential $\gamma$-ray energy spectrum $\frac{\mathrm{d} N_{\gamma}}{\mathrm{d}A\, \mathrm{d}\Omega\,\mathrm{d}t\,\mathrm{d} E_{\gamma}}$ at the main phase peak relative to pre-storm quiet time. For the two modeled snapshots, we find no statistically resolved change in the $\gamma$-ray flux at the current Monte Carlo precision.

% Reason for insignificant variation
\par
\begin{figure}[t]
    \centering
    \includegraphics[width=\linewidth]{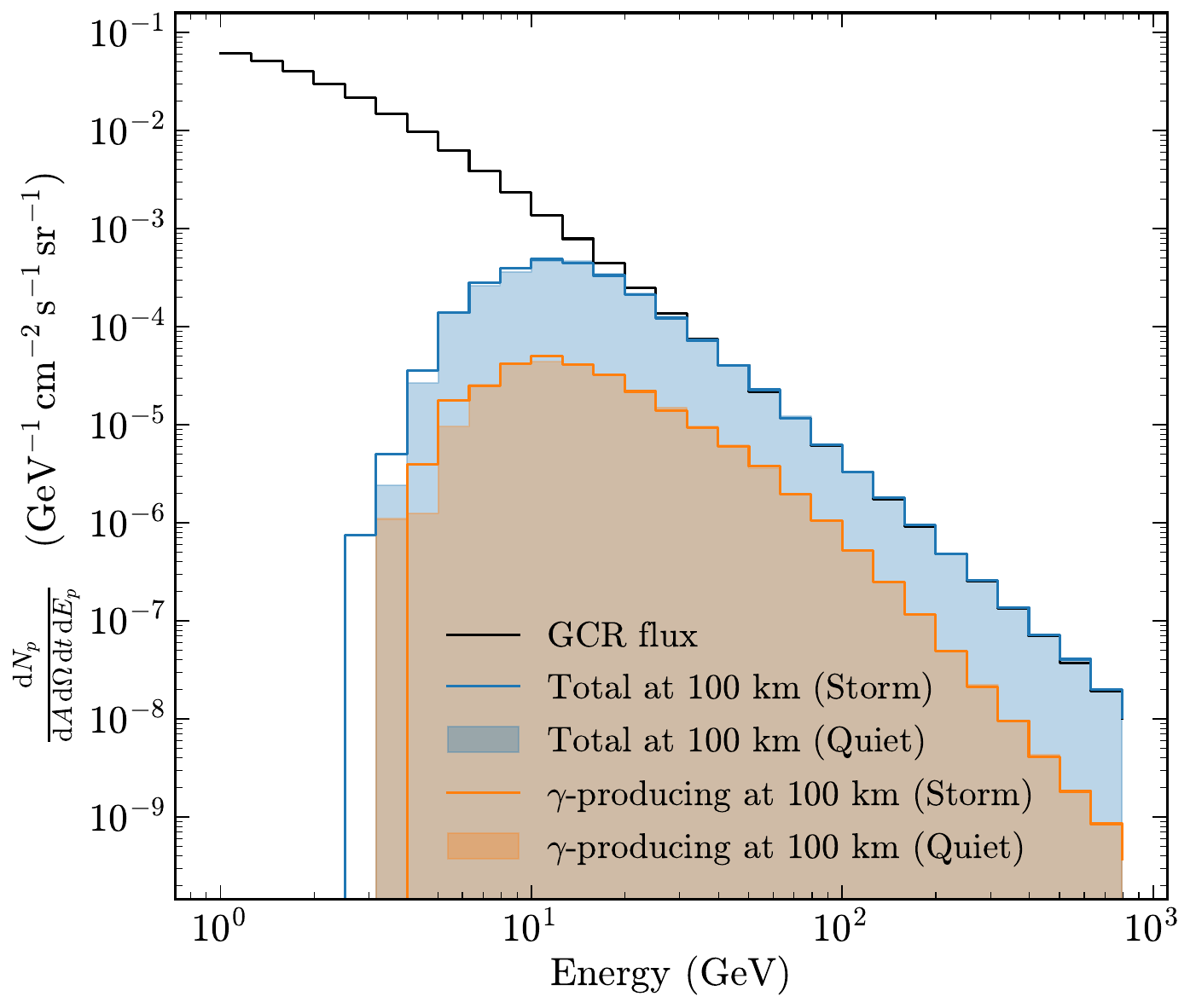}
    \caption{The black line shows the GCR proton flux at a distance of 1 AU from the Sun, calculated using Eq.~(\ref{eq:solar_modulation}). The blue line and the blue shaded region show the GCR proton flux reaching an altitude of $100~\text{km}$ on the initialization sphere at the main-phase peak and the pre-storm quiet period respectively, obtained from the simulation. The orange line and orange shaded region show the proton flux that leads to secondary $\gamma$-rays recorded at the detection sphere for both periods. We consider only those protons within latitude range of $[-25.5^\circ, 25.5^\circ]$ for calculation of GCR proton flux on the initialization sphere. }
    \label{fig:primary contribution}
\end{figure}

 Fig.~\ref{fig:primary contribution} shows the energy spectra of GCR proton reaching an altitude of $100~\text{km}$ on the initialization sphere at the main-phase peak and the pre-storm quiet period. During the storm maximum, the change in geomagnetic field allows protons with lower rigidities to penetrate into the atmosphere to produce secondary $\gamma$-rays. However, the dominant contributor to the observed limb flux remains GCR protons near $\sim 10~\text{GeV}$. Since these higher rigidity particles are insensitive to storm-time magnetic field perturbation, the net impact of the weakening of geomagnetic shielding does not produce a significant impact on the overall atmospheric $\gamma$-ray intensity.

\section{\label{sec:future work}Future Work}
% Useful to space neutron
\par Other than $\gamma$-ray radiation, neutron radiation from CR interaction is also of particular interest, in particular to near Earth space mission, since it can seriously affect human health and even food resources~\cite{Hatsuda_2023}. The neutron radiation to spacecraft in near Earth orbit is mainly contributed by the albedo neutron produced by CR particles colliding with nuclei in the Earth's atmosphere, local neutrons produced when CR particles collide with the spacecraft hull, and solar neutrons emitted during solar particle events~\cite{Dudkin_1996, Litvak_2017}. The Monte Carlo simulation presented in this work can be straightforwardly extended to model atmospheric albedo neutron flux and compute the corresponding radiation dose equivalent for orbital missions.

% Useful to neutrinos study
\par In recent years, the precise modeling of atmospheric neutrinos has attracted increasingly interest in astroparticle physics. For instance, atmospheric neutrinos constitute the major background obscuring the detection of the diffuse supernova neutrino background (DSNB)~\cite{Zhou_2024}, and they are also useful in understanding neutrino oscillation ~\cite{Abe_2013, Aartsen_2015}.

\par By benchmarking our simulation framework against \textsc{Fermi-LAT} $\gamma$-ray observations, we have tested the combined modeling of atmosphere, magnetosphere, primary CR, and particle interaction. Because most of the atmospheric $\gamma$-rays and neutrinos originate from the similar hadronic cascade process, namely $\gamma$ rays are produced predominantly through neutral pion decay while neutrinos are produced mainly from $\pi^\pm/K^\pm$ decay chains~\cite{Gaisser_2019}, this framework provides a starting point for extending our calculation to neutrinos transport simulation. For example, such an extension would allow us to study how the geomagnetic field affect the energy and angular distribution of atmospheric neutrinos.

\section{\label{sec:conclusion} Conclusion}
\par In this work, we presented a \textsc{Geant4}-based Monte Carlo simulation tool, which incorporates state-of-the-art atmospheric (\textsc{NRLMSIS2.0}) and magnetospheric (\textsc{IGRF-14} + \textsc{TA16}) models, to model atmospheric $\gamma$-ray production. We benchmarked our simulation results against \textsc{Fermi-LAT} observations, and showed that our simulation can reproduce the energy spectrum shape and angular distribution of Earth atmospheric $\gamma$-rays, but underestimated the intensity by $50\%$ at $30^\circ < \theta_\gamma < 60^\circ$. We also used our simulation to study the atmospheric $\gamma$-ray variation during geomagnetic storm, and showed that the change of geomagnetic field during a moderate storm should not produce a major impact on its intensity.

\section{\label{sec:acknowledgement} Acknowledgment}
We acknowledge use of NASA/GSFC's Space Physics Data Facility's OMNIWeb service, and OMNI data. Some of the results in this paper have been derived using the healpy and HEALPix packages. We acknowledge the support of the CUHK Central High Performance Computing Cluster, on which the computation in this work has been performed. The works of B.Y.O.X., C.F. and K.C.Y.N. are supported by RGC grants (14305822, 14308023), Joint NSFC/GRC grant (N CUHK456/22), and NSFC grant 12322517. Z. L. is supported by NSFC-RGC No.1226116036.

\appendix
\renewcommand{\thefigure}{A.\arabic{figure}}
\setcounter{figure}{0}

\section{\label{sec:Equations for Differential Flux}Equations for Differential Flux}
\subsection{\label{sec:Energy Spectrum (app)}Energy Spectrum}
\par Setting the general observable $Q$ in Eq.~(\ref{eq:Differential_flux_4}) to be the photon energy $E_\gamma$, we have:
\begin{equation*}
    \frac{\mathrm{d}N_{\gamma}(E_\gamma)}{\mathrm{d}E_\gamma\,\mathrm{d}t} = \sum_i \frac{1}{N_{\text{inj},i}} \sum_{j=1}^{N_{\text{inj},i}} \frac{\Delta N_\gamma(E_\gamma, {}^j\vec{x}_i)}{\Delta E_\gamma} w({}^j\vec{x}_i).
\end{equation*}

\par To express this as a differential intensity $\frac{\mathrm{d}N_{\gamma}(E_\gamma)}{\mathrm{d}A\,\mathrm{d}\Omega\,\mathrm{d}t\,\mathrm{d}E_\gamma}$, we divide it by the detection surface area $\Delta A$ and the detection solid angle $\Delta \Omega$:
\begin{align*}
    &\frac{\mathrm{d}N_{\gamma}(E_\gamma)}{\mathrm{d}A\,\mathrm{d}\Omega\,\mathrm{d}t\,\mathrm{d}E_\gamma} = \\
    &\quad \frac{1}{\Delta A \Delta \Omega} \sum_i \frac{1}{N_{\text{inj},i}} \sum_{j=1}^{N_{\text{inj},i}} \frac{\Delta N_\gamma(E_\gamma, {}^j\vec{x}_i)}{\Delta E_\gamma} w({}^j\vec{x}_i).
\end{align*}

\par When a secondary $\gamma$ particle hits the detection sphere, the longitude $\lambda_\gamma$ and colatitude $\delta_\gamma$ on the detection sphere, nadir angle $\theta_\gamma$ and azimuthal angle $\phi_\gamma$ to the arrival direction (the direction antiparallel to the momentum direction of $\gamma$ particle) are recorded (See Fig.~\ref{fig:angle_def}). The extra factor of $\Delta A \Delta \Omega$ are related to these quantities as:
\begin{equation}
    \Delta A \Delta \Omega = \int (R_{\text{det}}^2 \cos{\theta_\gamma} \sin{\delta_\gamma})(\sin{\theta_\gamma}) \mathrm{d} \delta_\gamma \mathrm{d} \lambda_\gamma \mathrm{d} \theta_\gamma \mathrm{d} \phi_\gamma,
\end{equation}
where the factor $\cos{\theta_\gamma}$ accounts for the area element normal to the photon incoming direction.

\subsection{\label{sec:Angular Distribution of Intensity}Angular Distribution of Intensity}
\par Setting the general observable $Q$ in Eq.~(\ref{eq:Differential_flux_4}) to be the phase space volume of detection surface and detection solid angle $Q=(A,\Omega)$, the differential element $\mathrm{d} Q$ is given by:
\begin{align}
    \mathrm{d}Q &= \mathrm{d}A \, \mathrm{d}\Omega = (R_{\text{det}}^2 \cos{\theta_\gamma} \sin{\delta_\gamma})(\sin{\theta_\gamma}) \, \mathrm{d}\delta_\gamma \, \mathrm{d}\lambda_\gamma \, \mathrm{d}\theta_\gamma \, \mathrm{d}\phi_\gamma \nonumber \\
    &= \frac{R_{\text{det}}^2}{4} \, \mathrm{d}(\cos{\delta_\gamma}) \, \mathrm{d}\lambda_\gamma \, \mathrm{d}(\cos{2\theta_\gamma}) \, \mathrm{d}\phi_\gamma.
\end{align}

\par Substituting this phase-space element into Eq.~(\ref{eq:Differential_flux_3}) gives:
\begin{align}
    &\frac{\mathrm{d}N_{\gamma}(\delta_\gamma,\lambda_\gamma,\theta_\gamma,\phi_\gamma)}{\mathrm{d}A\,\mathrm{d}\Omega\,\mathrm{d}t} = \frac{4}{R_{\text{det}}^2} \nonumber \\
    &\quad \times \sum_i \frac{1}{N_{\text{inj},i}} \sum_{j=1}^{N_{\text{inj},i}} \frac{\mathrm{d}N_\gamma(\delta_\gamma,\lambda_\gamma,\theta_\gamma,\phi_\gamma, {}^j\vec{x}_i)}{\mathrm{d}(\cos{\delta_\gamma}) \, \mathrm{d}\lambda_\gamma \, \mathrm{d}(\cos{2\theta_\gamma}) \, \mathrm{d}\phi_\gamma} w({}^j\vec{x}_i).
    \label{eq:app_angular_distribution}
\end{align}

\par To isolate the dependency of intensity on a single coordinate, we average over the remaining phase space parameters. For the azimuthal angle $\phi_\gamma$, averaging over $(\cos\delta_\gamma, \lambda_\gamma, \cos 2\theta_\gamma)$ yields:
\begin{align}
    \frac{\mathrm{d}N_{\gamma}(\phi_\gamma)}{\mathrm{d}A\,\mathrm{d}\Omega\,\mathrm{d}t} &= \frac{1}{\Delta(\cos{\delta_\gamma}) \, \Delta\lambda_\gamma \, \Delta(\cos{2\theta_\gamma})} \nonumber \\
    & \times \int \frac{\mathrm{d}N_{\gamma}(\delta_\gamma,\lambda_\gamma,\theta_\gamma,\phi_\gamma)}{\mathrm{d}A\,\mathrm{d}\Omega\,\mathrm{d}t} \, \mathrm{d}(\cos{\delta_\gamma}) \, \mathrm{d}\lambda_\gamma \, \mathrm{d}(\cos{2\theta_\gamma}),
\end{align}
where $\Delta$ denotes the selection range for each parameter. Substituting Eq.~(\ref{eq:app_angular_distribution}) and discretizing into bins of width $\Delta\phi_\gamma$ gives:
\begin{align}
    \frac{\mathrm{d}N_{\gamma}(\phi_\gamma)}{\mathrm{d}A\,\mathrm{d}\Omega\,\mathrm{d}t} &= \frac{4}{R_{\text{det}}^2 \, \Delta(\cos{\delta_\gamma}) \, \Delta\lambda_\gamma \, \Delta(\cos{2\theta_\gamma})} \nonumber \\
    &\quad \times \sum_i \frac{1}{N_{\text{inj},i}} \sum_{j=1}^{N_{\text{inj},i}} \frac{\Delta N_\gamma({}^j\vec{x}_i)}{\Delta\phi_\gamma} w({}^j\vec{x}_i).
    \label{eq:app_azimuthal_dist_final}
\end{align}

\par This is the formula used to calculate azimuthal angle ($\phi_\gamma$) distribution in Fig.~\ref{fig:east west eff} (Section~\ref{sec:Angular Distribution}).

\par Similarly, to isolate the dependency on nadir angle $\theta_\gamma$, we average the intensity over $(\cos\delta_\gamma, \lambda_\gamma, \phi_\gamma)$:
\begin{align}
    \frac{\mathrm{d}N_{\gamma}(\theta_\gamma)}{\mathrm{d}A\,\mathrm{d}\Omega\,\mathrm{d}t} &= \frac{1}{\Delta(\cos{\delta_\gamma}) \, \Delta\lambda_\gamma \, \Delta\phi_\gamma} \nonumber \\
    &\quad \times \int \frac{\mathrm{d}N_{\gamma}(\delta_\gamma,\lambda_\gamma,\theta_\gamma,\phi_\gamma)}{\mathrm{d}A\,\mathrm{d}\Omega\,\mathrm{d}t} \, \mathrm{d}(\cos{\delta_\gamma}) \, \mathrm{d}\lambda_\gamma \, \mathrm{d}\phi_\gamma.
\end{align}
Discretizing into angular bins of width $\Delta\theta_\gamma$ and noting that $\mathrm{d}(\cos 2\theta_\gamma) = 4 \sin\theta_\gamma \cos\theta_\gamma \, \mathrm{d}\theta_\gamma$, the estimator becomes:
\begin{align}
    \frac{\mathrm{d}N_{\gamma}(\theta_\gamma)}{\mathrm{d}A\,\mathrm{d}\Omega\,\mathrm{d}t} &= \frac{1}{R_{\text{det}}^2 \, \Delta(\cos{\delta_\gamma}) \, \Delta\lambda_\gamma \, \Delta\phi_\gamma} \nonumber \\
    &\quad \times \sum_i \frac{1}{N_{\text{inj},i}} \sum_{j=1}^{N_{\text{inj},i}} \frac{\Delta N_\gamma({}^j\vec{x}_i)}{\sin{\theta_\gamma} \cos{\theta_\gamma} \, \Delta\theta_\gamma} w({}^j\vec{x}_i),
    \label{eq:app_nadir_dist_final}
\end{align}
which corresponds to the nadir angle ($\theta_\gamma$) distribution presented in Fig.~\ref{fig:nadir angle} (Section~\ref{sec:Angular Distribution}).

\section{\label{sec:Simulation Input Parameters}Simulation Input Parameters}
\par Table~\ref{tab:input parameters} summarizes the input parameters used to configure the simulations. The ``Base" simulation sets its input parameters corresponding to $00:00$ UTC on 12 June 2008. It is used for comparing against \textsc{Fermi-LAT} observation in Section~\ref{sec_3}. The ``Peak" simulation and ``Quiet" simulation model the main phase peak of a geomagnetic storm at $02:05$ UTC on 17th July 2004 and the pre-storm quiet time $48$ hours prior to the peak, respectively. They are used to evaluate storm time variation in Section~\ref{sec_4}.

\par The solar modulation potential $\phi$ is taken from the monthly mean value provided by~\cite{Usoskin_2017}. All input parameter values for the magnetic field model are provided on the \textsc{TA16} model website~\cite{Andreeva_2016} (\url{https://geo.phys.spbu.ru/~tsyganenko/modeling.html}). These values either come from or are derived from solar wind dynamic pressure $P_d$, the $\textrm{SYM-H}$ index, interplanetary magnetic field (IMF) components, and solar wind speed from the High-Resolution \textsc{OMNI} interplanetary data~\cite{King_2005}. The corrected $\textrm{SYM-H}$ index is defined as $\text{SYM-H}_c=0.8 \cdot \textrm{SYM-H} -13 \sqrt{P_d}$~\cite{Tsyganenko_1996, Andreeva_2016}. The solar-wind-magnetosphere coupling index $N$ is defined in~\cite{Newell_2007}. The corrected $\textrm{SYM-H}$ index $\text{SYM-H}_c$ enters the \textsc{TA16} model in the form of centered $30$-minute sliding masked average $\langle \text{SYM-H}_c \rangle$, while the coupling index $\langle N \rangle$ and IMF $y$-component $\langle B_y^{(\text{IMF})} \rangle$ are slide averaged over $30$-minute trailing intervals. The Solar $F_{10.7}$ radio data are obtained from the solar Radio Monitoring Program operated by the National Research Council and Natural Resources Canada with support from the Canadian Space Agency (\url{https://www.spaceweather.gc.ca/forecast-prevision/solar-solaire/solarflux/sx-3-en.php}), and $Ap$ data are obtained from the National Centers for Environmental Information (\url{https://www.ncei.noaa.gov/products/geomagnetic-indices}).

\begin{figure}[t]
    \centering
    \includegraphics[width=\linewidth]{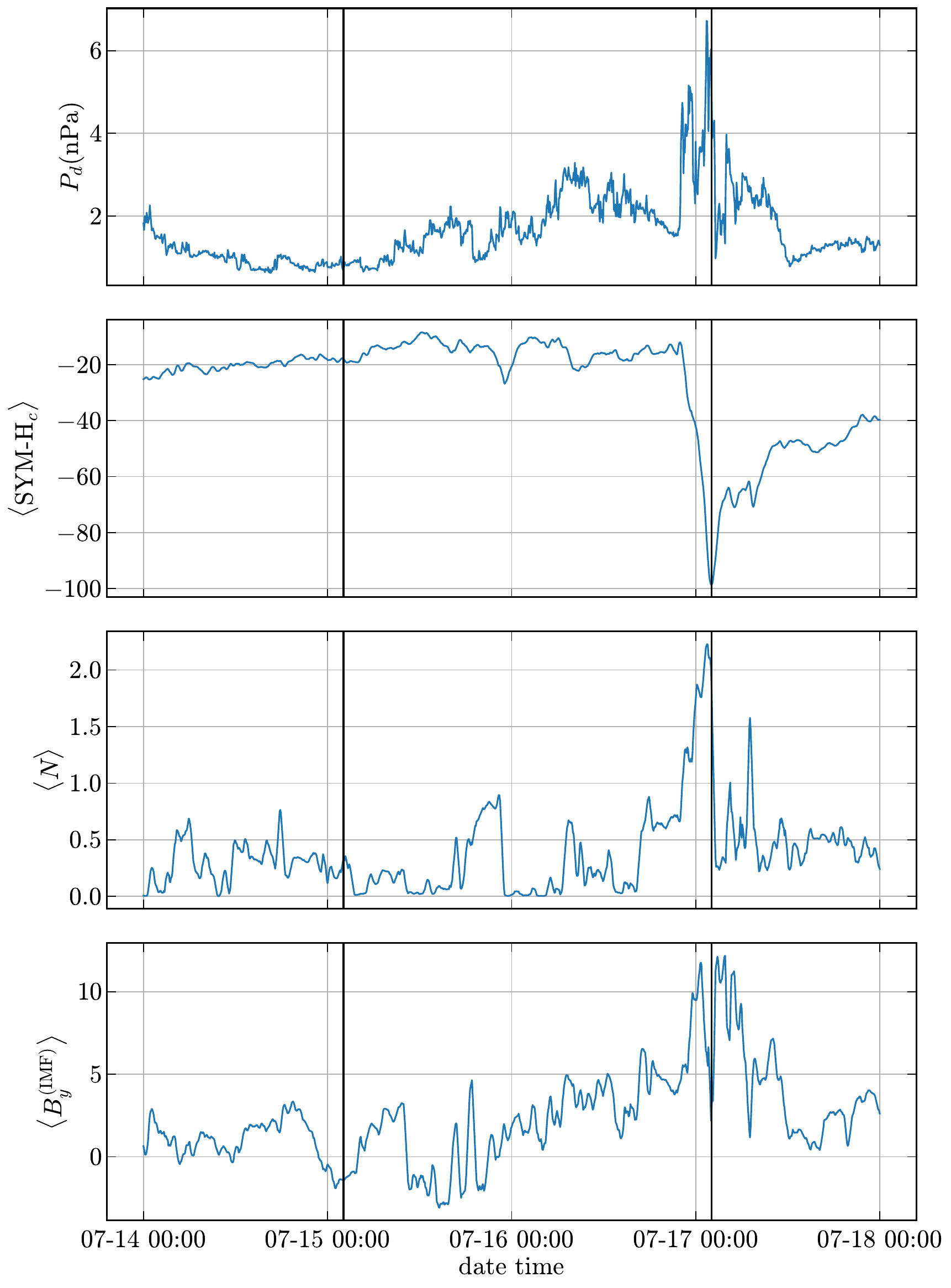}
    \caption{Input parameters $P_d$, $\langle \text{SYM-H}_c \rangle$, $\langle N \rangle$, $\langle B_y^{(\text{IMF})} \rangle$ (See their definition in Table~\ref{tab:input parameters}) within the period of 14 July 2004 and 18 July 2004. The vertical lines mark the two geomagnetic field snapshots selected for simulation: the main phase peak at $02:05$ UTC on 17th July 2004, and a pre-storm quiet time 48 hours prior to the peak.}
    \label{fig:magnetic_field_param}
\end{figure}

\begin{table*}[hbt!]
    \begin{center}
    \centering
    \small % or \scriptsize for even smaller text
    \begin{tabular}{ l l l l l }
    \hline
    \hline
    Parameters & Description & Base & Quiet & Peak \\
    \hline
    Date & Year/Month/Day & 2008/6/12 & 2004/7/15 & 2004/7/17 \\
    UTC time & Hour:Minute & 00:00 & 02:05 & 02:05 \\
    \hline
    $\phi$ & solar modulation potential $[\textrm{MV}]$ & 463 & 700 & 700 \\
    \hline
    $P_d$ & solar wind dynamic pressure $[\textrm{nPa}]$ & 0.9 & 0.73 & 4.81 \\
    $\langle \text{SYM-H}_c \rangle$ & average corrected $\textrm{SYM-H}$ index & -13.2 & -18.0 & -98.6 \\
    $\langle N \rangle$ & solar-wind-magnetosphere coupling index & 0.0602 & 0.3329 & 1.8044 \\
    $\langle B_y^{(\text{IMF})} \rangle$ & $y$-component of IMF magnetic field in GSW coordinates $[\textrm{nT}]$ & 1.41 & -1.45 & 2.95 \\
    $\psi$ & dipole tilt angle $[\textrm{rad}]$ & 0.3868 & 0.1964 & 0.1941 \\
    $V_x$ & $x$-component of solar wind speed in GSE coordinates $[\textrm{km}/\textrm{s}]$ & -324.1 & -448.9 & -464.4 \\
    $V_y$ & $y$-component of solar wind speed in GSE coordinates $[\textrm{km}/\textrm{s}]$ & -1.4 & 15.1 & 22.6 \\
    $V_z$ & $z$-component of solar wind speed in GSE coordinates $[\textrm{km}/\textrm{s}]$ & -13.8 & 20.0 & 19.7 \\
    \hline
    $F_{10.7}^{(p)}$ & Daily $F_{10.7}$ index for previous day & 65.7 & 138.1 & 146.5 \\
    $\langle F_{10.7} \rangle$ & $81$ day average of $F_{10.7}$ centered on input time & 66.7 & 111.7 & 112.0 \\
    $Ap$ & Daily value of $Ap$ index & 3 & 6 & 21 \\
    \hline
    \hline
    \end{tabular}
    \caption{Input parameters used in constructing the primary CR flux (second block), combined magnetic field of \textsc{IGRF-14} model and \textsc{TA16} model (third block), and the \textsc{NRLMSIS2.0} atmosphere model (fourth block).}
    \label{tab:input parameters}
    \end{center}
\end{table*}

\clearpage

\bibliography{reference.bib}

\end{document}